\documentclass[pra, twocolumn, nofootinbib, superscriptaddress, citeautoscript, nobibnotes, nofootinbib, aps]{revtex4-2}

\usepackage[]{standalone}
\usepackage{import}
\usepackage[utf8]{inputenc}
\usepackage[T1]{fontenc}
\usepackage{cmap}
\usepackage{graphicx}
\usepackage{mathtools}

\usepackage[hyperfootnotes=false,breaklinks=true]{hyperref}
\usepackage{setspace}
\hypersetup{
 bookmarksopen=true,
 bookmarksopenlevel=1,
 colorlinks=true,
 linkcolor=blue,
 anchorcolor=blue,
 citecolor=blue,
 filecolor=blue,
 urlcolor=blue,
 pdfpagemode=UseOutlines,
 pdfstartview={XYZ null null 1},
 linktocpage=true,
}
\usepackage{amsmath}
\allowdisplaybreaks  %allow page break in long math derivations
\usepackage{amssymb}
\usepackage{amstext}
\usepackage{amsfonts}
\usepackage{mathrsfs}
\usepackage{amsthm}
\usepackage{dsfont}
\usepackage{bm}
\usepackage{braket}
\usepackage{physics}
\usepackage{enumitem}
\usepackage[
 capitalise,
]{cleveref}

\usepackage{svg}

\usepackage{pgfplots}
\pgfplotsset{compat=newest}
\usepackage{tikz}
\usetikzlibrary{
  positioning,
  shapes.geometric,
  arrows,
  arrows.meta,
  backgrounds,
  fit,
  intersections,  
}
\usepackage[english]{babel}
\usepackage{qcircuit} 
\usepackage{algorithm,algorithmic}
\usepackage{notes2bib}
\bibnotesetup{
  note-name = ,
  use-sort-key = false
}
\usepackage{comment}

\theoremstyle{plain}

\theoremstyle{definition}

\newcommand{\mycomment}[1]{}

\usepackage{relsize}
\usepackage{cancel}

\makeatletter
\def\blfootnote{\xdef\@thefnmark{}\@footnotetext}

\begin{document}

\blfootnote{This manuscript has been authored by UT-Battelle, LLC, under Contract No. DE-AC0500OR22725 with the U.S. Department of Energy. The United States Government retains and the publisher, by accepting the article for publication, acknowledges that the United States Government retains a non-exclusive, paid-up, irrevocable, worldwide license to publish or reproduce the published form of this manuscript, or allow others to do so, for the United States Government purposes. The Department of Energy will provide public access to these results of federally sponsored research in accordance with the DOE Public Access Plan (https://energy.gov/doe-public-access-plan).}

\title{Disentanglers.jl --- Algorithms, Applications, and Profiling at Scale}

\author{Amit Jamadagni}  
\email{gangapurama@ornl.gov}
\affiliation{Computational Sciences and Engineering Division, %
Oak Ridge National Laboratory, %
Oak Ridge, Tennessee 37831, USA}

\author{Eugene Dumitrescu}  
\email{dumitrescuef@ornl.gov}
\affiliation{Computational Sciences and Engineering Division, %
Oak Ridge National Laboratory, %
Oak Ridge, Tennessee 37831, USA}

% \date{\today}
\begin{abstract}
We provide a software package that, within a tensor network formalism, unifies state preparation, circuit compilation, and the optimization of a locally purified density operator's representation complexity. 
% We highlight Disentangler.jl's applicability by demonstrate disentangler algorithms .
By providing a unified framework, we are able to quickly evaluate the performance of a wide class of different subroutines and profile their performance in each application area. We describe our software framework, including the salient algorithms involved, and provide empirical scaling results in all three application areas. We also describe future open research directions that will extend the space of applications as well as improve performance.  
\end{abstract}
\maketitle

\tableofcontents

% -- \ --- / --

\section{Introduction} \label{sec:Introduction}

Tensor networks (TNs) have emerged as powerful tools that, when possible, efficiently represent quantum states at scale~\cite{Schollwock_2011, Orus_2014}. The key idea, that facilitates the efficient representation, is that small contributions to the many-body entanglement can be truncated and the resulting approximation errors recorded. Although unitaries or isometries are well known to generate entanglement in a tensor network, the same isometric action can prune correlations i.e., disentangle the representation. We term such isometries or unitaries as \textit{disentanglers}~\cite{Vidal_2007, Evenbly_2009, Harada_2018, Hauschild_2018, Fux_2025, Wu_2025}. These find applications in circuit compilation~\cite{Ran_2020}, circuit compression~\cite{Gibbs_2025, Le_2025} and also in optimizing various tensor network representations~\cite{Jamadagni_2026}.

\begin{figure}[t!]
    \centering
    \includegraphics[width=\linewidth]{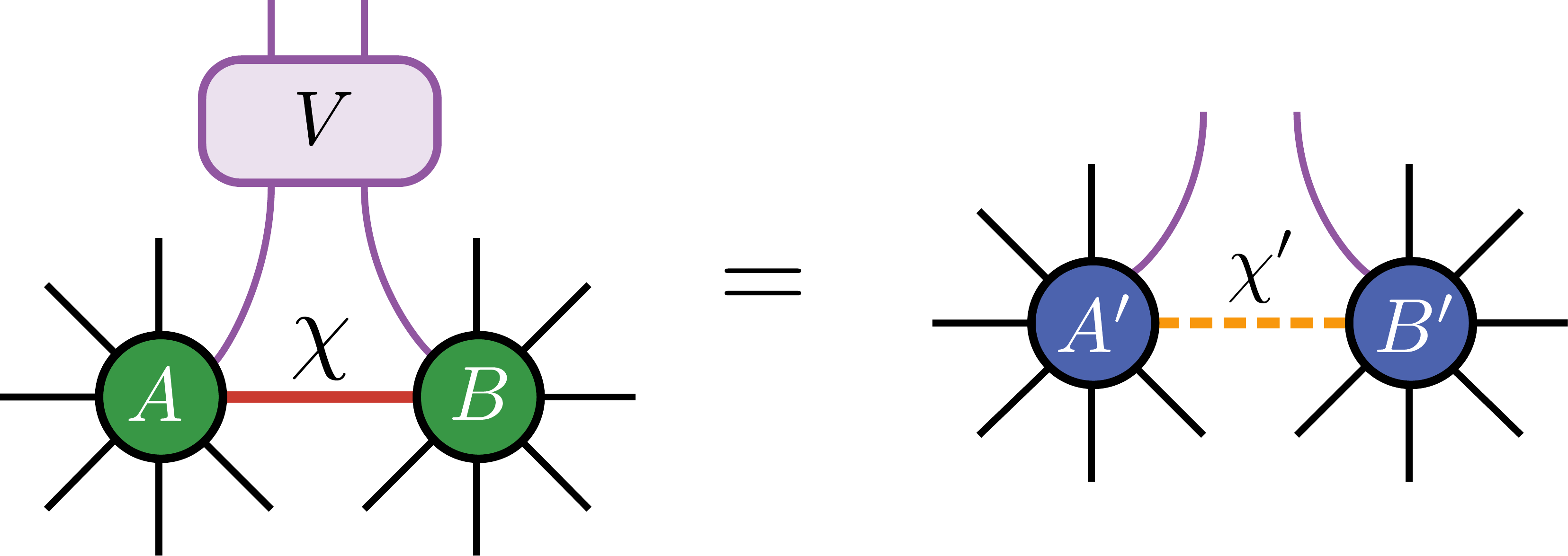}
    \caption{The action of the disentangling isometry, $V$ prunes the correlations encoded in the virtual bond $\chi$. That is, the isometry reduces the entropy associated with the singular values of the virtual bond $\chi$, that might result in a compressed representation with $\chi' < \chi$.}
    \label{fig:disentanglers_main}
\end{figure}

In this work, we introduce \textsf{Disentanglers.jl}, a Julia~\cite{Julia-2017} package that implements several disentangling algorithms. Specifically, the package includes Riemannian manifold-, tensor sketch-, and environment-based disentangling algorithms. The central theme that these algorithms address is to find unitaries or isometries\footnote{An isometry, $U$ is a semi-unitary satisfying the constraint $U^{\dag}U=\mathds{1}$.} that reduce the number of correlations—and, equivalently, the entropy—encoded in a tensor network representation, see Fig.~\ref{fig:disentanglers_main}. It is important to note that the different disentangling algorithms are effective at reducing the entropy associated with a given representation; however this does not always imply that the corresponding representation is compressed (in terms of memory usage). In other words, compressed representations \textit{may} emerge as a by-product as a result of employing the different disentangling algorithms, however this is not \textit{always} a guarantee.  

In the rest of the work, while we mainly focus on disentangling tensor network representations that approximate different quantum phenomena, we note that the algorithms remain generic and can be employed to optimize data structures (equivalent tensor network representations) that appear in other domains, for instance: data science~\cite{Bengua_2017, Dilip_2022}, machine learning~\cite{Stoudenmire_2017, Huggins_2019}, fluid dynamics~\cite{Gourianov_2022} to mention a few. 

In Sec.~\ref{sec:disentangling_algos}, we begin by introducing three main disentangling algorithms. In Sec.~\ref{sec:profiling_fbd}, we evaluate their performance in disentangling a wide range of tensor network representations. In Sec.~\ref{sec:random}, we first examine their ability to disentangle random normalized tensors. Next, in Sec.~\ref{sec:spc}, we profile the performance of algorithms to disentangle qubit and qudit matrix product state (MPS) representations~\cite{Perez_2007}. Further, in Sec.~\ref{sec:mpod}, we assess the performance of the algorithms in compressing matrix product operators (MPO) that encode the dynamics of different Hamiltonians. Finally, in Sec.~\ref{sec:dlpdo}, we optimize locally purified density operators (LPDO) representations, which efficiently encode mixed quantum states~\cite{Werner_2016}. We conclude in Sec.~\ref{sec:conclusion} by summarizing our findings, outlining strategies for improving the algorithms, and identifying opportunities for applying them in other applications.

\section{Disentangling algorithms}\label{sec:disentangling_algos}
In this section, we briefly introduce and review the main disentangling algorithms present in the \textsf{Disentanglers.jl} package. We broadly review the mechanics of the different disentangling algorithms and later, in Sec.~\ref{sec:profiling_fbd}, we profile their performance. 

\begin{figure*}[t!]
    \centering
    \includegraphics[width=0.8\linewidth]{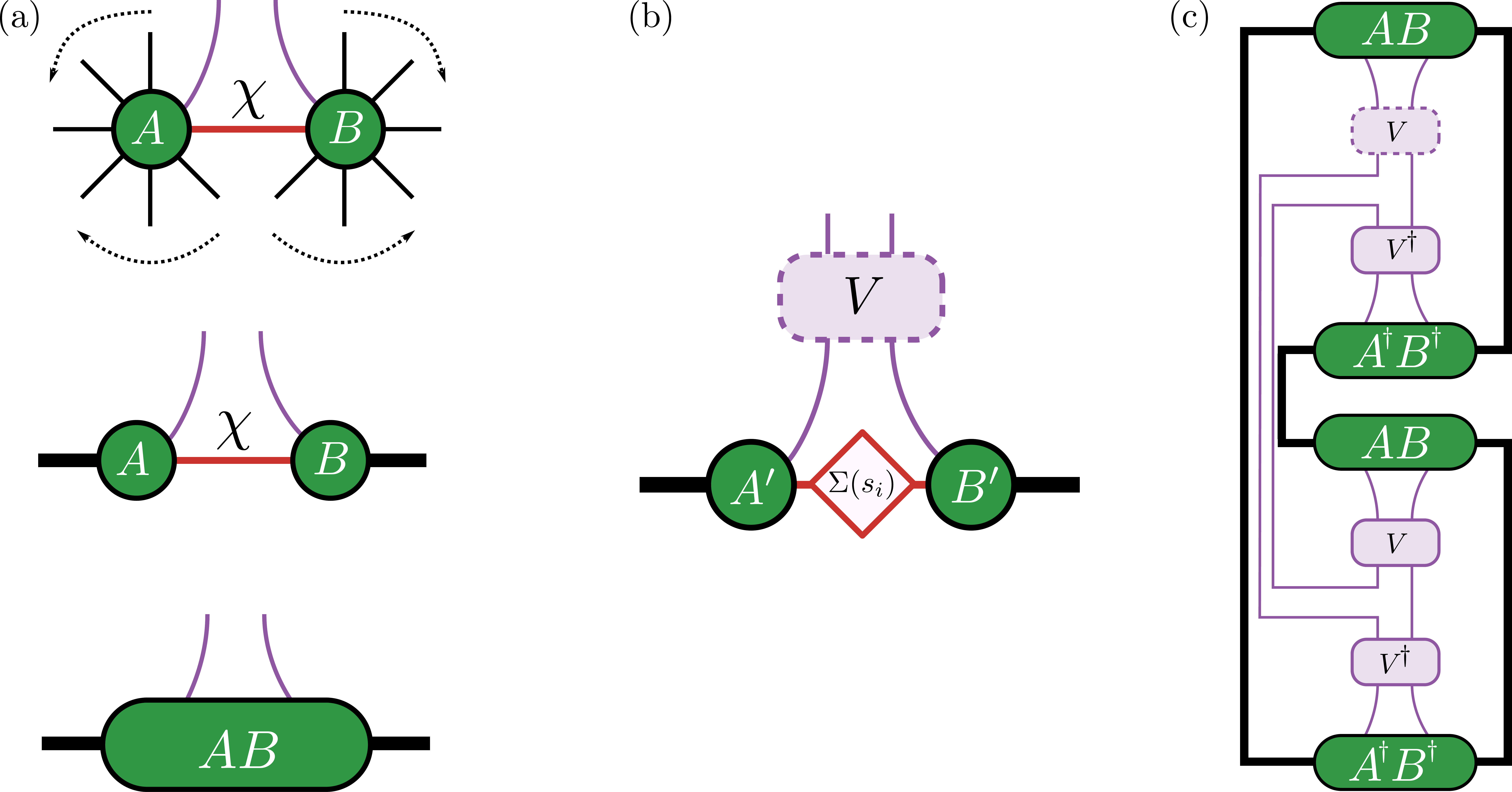}
    \caption{(a, top) Different disentangling algorithms reduce the entropy associated with the virtual index (in red) by applying an isometry to the purple indices; black indices represent neighboring indices. (a, middle) Before applying the different disentangling algorithms, the neighboring indices are combined into a single index (shown as enlarged black indices). (a, bottom) The tensors acted on by the isometry are contracted over their common virtual index (in red). This initialization shown in (a, bottom) is common to all the disentangling algorithms. For Riemannian disentanglers, we use different objective functions. (b) We employ the $\alpha$-Renyi entropy, $S_\text{ent}^{\alpha}$, as the objective function, and find an isometry $V \in \mathcal{M}$, where $\mathcal{M}$ is the manifold, that minimizes the entropy associated with the singular values $s_{i}$. Specifically, an SVD on the combined object shown in (a, bottom) yields $A'\Sigma(s_{i})B'$, where $s_{i}$ are the singular values. (c) We employ the second-Renyi entropy, $S_\text{sr} = -\log(\Tr(\rho^{2}))$, as the objective function, with $\Tr(\rho^{2})$ being computed using the non-trivial contraction. That is, we search for an isometry $V \in \mathcal{M}$ that minimizes $S_\text{sr}$.}
    \label{fig:benchmarking_are_sre}
\end{figure*}
 
\subsection{Riemannian manifold-based optimization}
The search for an optimal unitary or isometry that minimizes the entropy of a tensor network representation can be streamlined by employing tools from differential geometry. Manifolds are topological spaces that are locally Euclidean. When equipped with a Riemannian metric, i.e., a smoothly varying inner product on each tangent space, a manifold becomes a Riemannian manifold. The unitary matrices form the unitary group, which inherits the structure of a Riemannian manifold when equipped with a suitable metric. Similarly, isometric matrices belong to Stiefel manifolds, while the subspaces spanned by their columns are represented by Grassmannian manifolds.

% Manifold-based optimization
Riemannian optimization techniques have recently gained popularity since they constrain the search to a problem-specific manifold~\cite{Hauru_2021, Luchnikov_2021, Ramirez_2025, Le_2025, Wei_2025, rogerson_2024, Miao_2024, Pablo_2026, Gaikwad_2025}. A typical workflow for such techniques, involves computing a search direction in the tangent space and retracting the update onto the manifold. See Alg.~\ref{alg:ropt-routine} for details. The package ecosystem in Julia facilitates integration across packages, leading to rapid prototyping and development of new packages. We use this modular approach to develop Riemannian manifold-based disentanglers. \textsf{Manifolds.jl}~\cite{Axen_2023} provides objects for working with different manifolds, while \textsf{Manopt.jl}~\cite{Bergmann_2022} provides solvers for optimization on them. We rely on different differentiation engines in \textsf{DifferentiationInterface.jl} for obtaining derivatives (defaulting to automatic differentiation with \textsf{Zygote.jl}). This integration offers support for optimizing objective functions whose analytical derivatives are difficult to derive or are unavailable in closed form. Furthermore, this modular integration makes it easier to incorporate new features or algorithms developed across the different packages.

\begin{algorithm}[H]
\caption{Outline of the Riemannian manifold-based optimization}
\label{alg:ropt-routine}
% \LinesNumbered
\begin{algorithmic}[1]
        \STATE Choose a manifold, $\mathcal{M}$ (here Unitary/Stiefel/Grassmannian)
        \STATE Define an objective function, $f_\text{opt}(U)$, parameterized by unitary/isometry $U \in \mathcal{M}$ that returns a real number
        \STATE If gradients are required, define the gradient of the objective function $\nabla f_\text{opt}(U)$ (numerical derivative computed using an engine from \textsf{DifferentiationInterface.jl}, we default to \textsf{Zygote.jl})
        \STATE Initialize a random point (here unitary/isometry), $U_\text{init} \in \mathcal{M}$
        \STATE Select a solver from \textsf{Manopt.jl} with $f_\text{opt}(U)$, $\nabla f_\text{opt}(U)$ and $U_\text{init}$ (random initialization to the solver) as the parameters
        \STATE The solver returns a point that optimizes the objective function
\end{algorithmic}
\end{algorithm}

\subsection{Tensor Sketching (TS)}
% Introduction to TS
Recently, randomized tensor-sketching methods have been used to disentangle tensor representations. In Ref.~\onlinecite{Slagle_2021}, the author introduces an algorithm based on these ideas to efficiently disentangle a given tensor. The core idea relies on identifying dominant subspaces through random projections, leading to the construction of a disentangling isometry.

We review the algorithm as outlined in the above reference. Consider a tensor $A$ with three indices, say $a, b, k$, denoted by $A_{k, ab}$. The algorithm constructs an isometry $U_{ij, k}$ that acts on the index $k$ and reduces the entanglement between the grouped indices $(a, i)$ and $(b, j)$. This is analogous to the configuration in Fig.~\ref{fig:benchmarking_are_sre}(a, bottom) where the purple indices when grouped correspond to the $k$ index, while the thick black bonds represent the $(a, b)$ indices.

\begin{figure*}[t!]
    \centering
    \includegraphics[width=\linewidth]{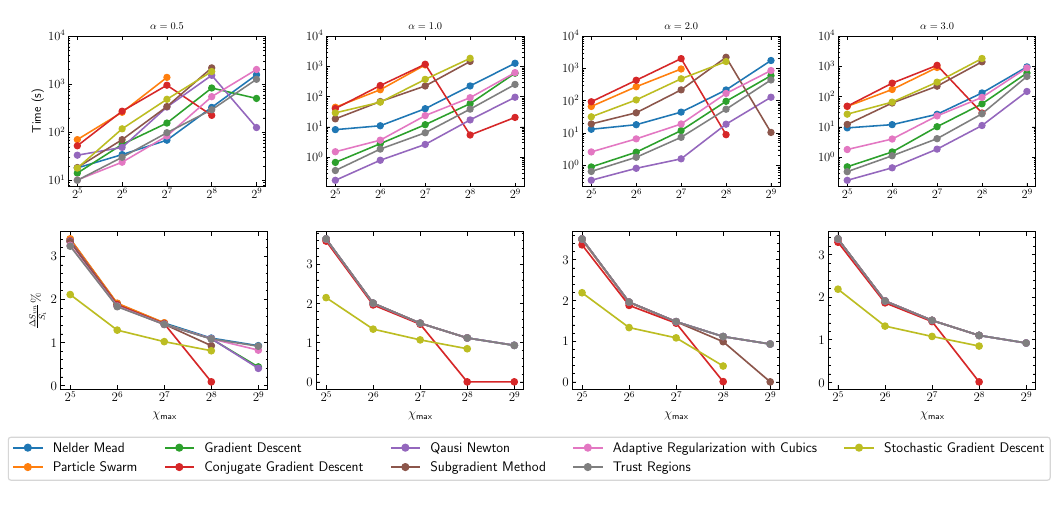}
    \caption{Performance of the Riemannian manifold-based disentangler using $S_\text{ent}^{\alpha}$ as the objective function, with $\alpha \in \{0.5, 1, 2, 3\}$, for different \textsf{Manopt.jl} solvers (as in the legend). (Top) Time required to minimize the $\alpha$-Renyi entropy, (bottom) relative percentage decrease in the von Neumann entropy of the singular values, $\frac{\Delta S}{S_{i}}\%$, after applying the optimized isometry. Both quantities are averaged over 500 random tensors and plotted as a function of $\chi_\text{max}$, the initial dimension of the virtual index. The same 500 random tensors are used as input across the different objective functions and the solvers. Overall, the computation time required for disentangling increases with $\chi_\text{max}$ while $\frac{\Delta S}{S_{i}}\%$ decreases.}
    \label{fig:alpha_renyi_entropy}
\end{figure*}

The algorithm begins by sampling a random vector of length $\text{dim}(k)$ and contracting it with $A$. This effectively projects the tensor into a matrix with indices $(a, b)$. It then computes the dominant left and right singular subspaces of this matrix, denoted by $\alpha_{a}$ and $\alpha_{b}$. Next, it projects the original tensor onto these dominant subspaces, forming $D_{a} = A_{k,ab}\alpha_{b}$ and $D_{b} = A_{k,ab}\alpha_{a}$ (the contractions over the common indices are implied). It then performs the truncated singular value decomposition (SVD) of $D_{a}$ and $D_{b}$, resulting in $L_{a}S_{a}R_{a}^{\dag}$ and $L_{b}S_{b}R_{b}^{\dag}$. Finally, it projects the original tensor using the truncated semi-unitaries, $\tilde{R}_{ia}$ and $\tilde{R}_{jb}$, resulting in $B_{k,ij} = A_{k,ab}\tilde{R}_{ia}\tilde{R}_{jb}$. Applying Gram-Schmidt orthonormalization to $B_{k,ij}^{\dag}$ yields the disentangling isometry. For profiling, we integrate the Julia version of the implementation as developed by the author~\cite{Kevin_2021_sp} as a module in the \textsf{Disentanglers.jl} package. 

\subsection{Evenbly-Vidal (EV)}
% Introduction to EV
In Ref.~\onlinecite{Evenbly_2009}, the authors introduce a protocol for estimating an isometry that disentangles a tensor network representation. Originally introduced in the context of optimizing the multiscale entanglement renormalization ansatz (MERA), this protocol can be applied in a more generic context. The algorithm proceeds in two steps. First, the environment $\mathcal{E}$ of the isometry to be updated is constructed by contracting the surrounding network. Next, the environment is decomposed using an SVD, as $\mathcal{E} = L\Sigma M^{\dag}$, and the isometric update is given by $ML^{\dag}$. In the current scenario, we adapt the protocol to disentangle a given tensor network~\cite{Hauschild_2018}, as detailed in Sec.~\ref{sec:pada}. See also Fig.~\ref{fig:evenbly_vidal}.

% \subsection{Orthogonal Procrustes Problem}

\section{Profiling Disentanglers}
\label{sec:profiling_fbd}
In this section, we evaluate the performance of the disentangling algorithms introduced in Sec.~\ref{sec:disentangling_algos}. These algorithms have been deployed in a variety of scenarios. For instance, they have been used to disentangle Matrix Product States (MPS), thereby resulting in unitaries that allow for the compilation of MPS representations on quantum devices~\cite{Ran_2020, Ben_Dov_2024, sims_goh_2026}. In the context of encoding dynamics, disentangling strategies have been used to compress unitary circuits, thereby leading to shallower circuit depths~\cite{Le_2025, Gibbs_2025}. More recently, disentanglers have also been used to optimize various tensor network representations, including Locally Purified Density Operators (LPDOs), that efficiently encode mixed quantum states~\cite{Werner_2016, Jamadagni_2026}. In this section, we explore how different disentangling algorithms perform across diverse scenarios, leading to a two-fold advantage: it demonstrates the versatility of the \textsf{Disentanglers.jl} package for immediate use while also providing comparative insights into algorithmic performance.

\begin{figure*}[t!]
\begin{minipage}{\textwidth}
    \centering
    \includegraphics[width=0.9\linewidth]{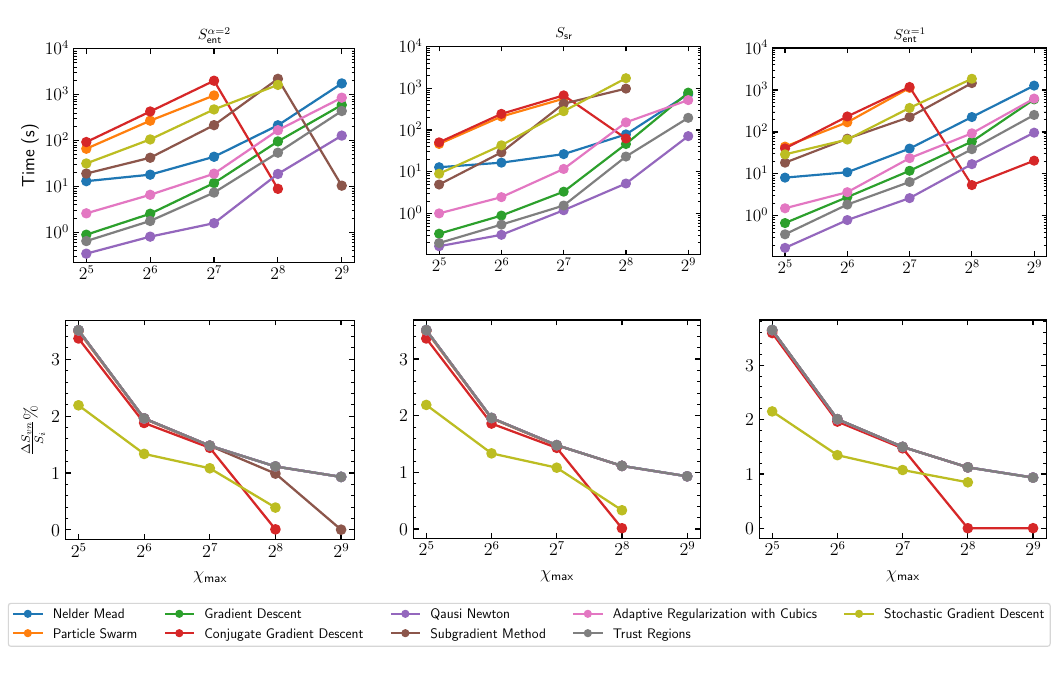}
    \caption{Performance of the different solvers from \textsf{Manopt.jl} using (left) $S_\text{ent}^{\alpha=2}$, (middle) $S_\text{sr}$, and (right) $S_\text{ent}^{\alpha=1}$ as objective functions. Comparing the performance of SVD-based objective functions $S_\text{ent}^{\alpha=2}$ and $S_\text{ent}^{\alpha=1}$ with $S_\text{sr}$ reveals that the additional SVD in $S_\text{ent}^{\alpha}$ has little effect on solver performance, with the qualitative trends largely remaining similar across objective functions and solver choices. (Top) Computation time required to minimize the corresponding objective functions; (bottom) relative percentage decrease in the von Neumann entropy of the singular values, $\frac{\Delta S}{S_{i}}\%$, after applying the optimized isometry. Both quantities are plotted as a function of $\chi_\text{max}$, the initial dimension of the virtual index, and averaged over 500 random input tensors. The same initial random tensors are used for each solver, as in Fig.~\ref{fig:alpha_renyi_entropy}.}
    \label{fig:second_renyi_entropy}
\end{minipage}
\end{figure*}

\subsection{Random Tensors}
\label{sec:random}
To benchmark each algorithm's performance, we begin with the scenario of disentangling a random normalized four-indexed tensor. Let us consider four indices, $(l_{1}, r_{1}, l_{2}, r_{2})$, and a maximum rank $\chi_\text{max}$ satisfying $\chi_\text{max} \leq \min(l_{1} \times l_{2}, r_{1} \times r_{2})$. Let $M_{1}$ and $M_{2}$ be random complex matrices of dimensions $(l_{1} \times l_{2}, \chi_\text{max})$ and $(r_{1} \times r_{2}, \chi_\text{max})$, respectively, with their QR-decompositions given by $M_{1} = Q_{1}R_{1}$ and $M_{2} = Q_{2}R_{2}$. In addition, we generate a real diagonal matrix, $\Sigma$, whose diagonal is a normalized random vector of length $\chi_\text{max}$. The random normalized tensor is then given by appropriately reshaping the matrix $Q_{1}\Sigma Q_{2}^{\dag}$ as a four-indexed tensor. 

The isometry acts on the indices ($l_{1}, r_{1}$) of the reshaped four-legged tensor. To accurately profile the performance of different disentanglers, we record various performance metrics averaged over 500 realizations of such random normalized tensors. The algorithms in \textsf{Disentanglers.jl} are designed to use pure Julia multi-dimensional arrays internally to maintain consistent data structures across algorithms and accurately measure computation time. However, to facilitate integration with other tensor network and optimization algorithms~\cite{Brantner_2026}, the interface accepts a tensor of type \texttt{ITensor} (as defined in \textsf{ITensors.jl}) and returns the optimal isometry in the same format. This design supports the integration of the package into the broader Julia ecosystem.

\subsubsection{Riemannian manifold-based optimizers\label{sec:rmbo}}
Earlier, in Algorithm~\ref{alg:ropt-routine}, we outlined a general Riemannian manifold-based optimization routine that returns an isometry by minimizing a selected objective function. As our interest lies in reducing the entropy associated with a given tensor network representation, we now describe two different yet related entropy-based objective functions that can be used in the optimization routine. We then employ different solvers from the \textsf{Manopt.jl} package to evaluate their performance with each objective function. For benchmarking, we use the previously introduced four-legged random normalized tensors with dim($l_{1}$) = dim($r_{1}$) = 2. Thus, we optimize over the manifold of $4 \times 4$ unitary matrices to minimize the entropy-based objective functions.

\subsubsection*{$\alpha$-Renyi entropy}

Disentangling a virtual index involves minimizing the correlations it encodes. In the context of the Riemannian disentanglers, one way to achieve this is to minimize the $\alpha$-Renyi entropy of the singular values $s_i$ obtained after applying the isometry:
\begin{equation}
S^{\alpha}_{\text{ent}} = \frac{1}{1-\alpha}\log(\sum_{i}s_{i}^{2\alpha}),
\end{equation}
see also Fig.~\ref{fig:benchmarking_are_sre}(b). In the limit of $\alpha \rightarrow 1$, $S_\text{ent}^{\alpha}$ reduces to the Von-Neumann entropy: 
\begin{equation}
S_{\text{vn}} = -\sum_{i}s_{i}^{2}\log s_{i}^{2}.
\end{equation}

Having defined the objective function, we profile the performance of different solvers from Manopt.jl as shown in Fig.~\ref{fig:alpha_renyi_entropy}. Among the solvers compared, \texttt{Quasi Newton} and \texttt{Trust Regions} achieve the largest entropy reductions, as indicated by the relative percentage decrease in von Neumann entropy $\frac{\Delta S}{S_{i}}\%$, while requiring shorter computation times. At lower $\alpha$, all the solvers exhibit similar runtimes where as at higher $\alpha$ their runtimes diverge, with some solvers becoming relatively slower. The relative percentage decrease in entropy diminishes with increase in $\chi_\text{max}$, suggesting that the solvers become relatively less effective at finding isometries that minimize the objective function, $S_{\text{ent}}^{\alpha}$. We also notice that some of the solvers trade time for minimizing entropy and hence appear to run faster. For instance, conjugate gradient descent at higher $\chi_\text{max}$ across all $\alpha$ runs faster. However, it does not change the von Neumann entropy associated with the singular values. 

\subsubsection*{Second-Renyi entropy}

\begin{figure}[h]
    \centering
    \includegraphics[width=0.65\linewidth]{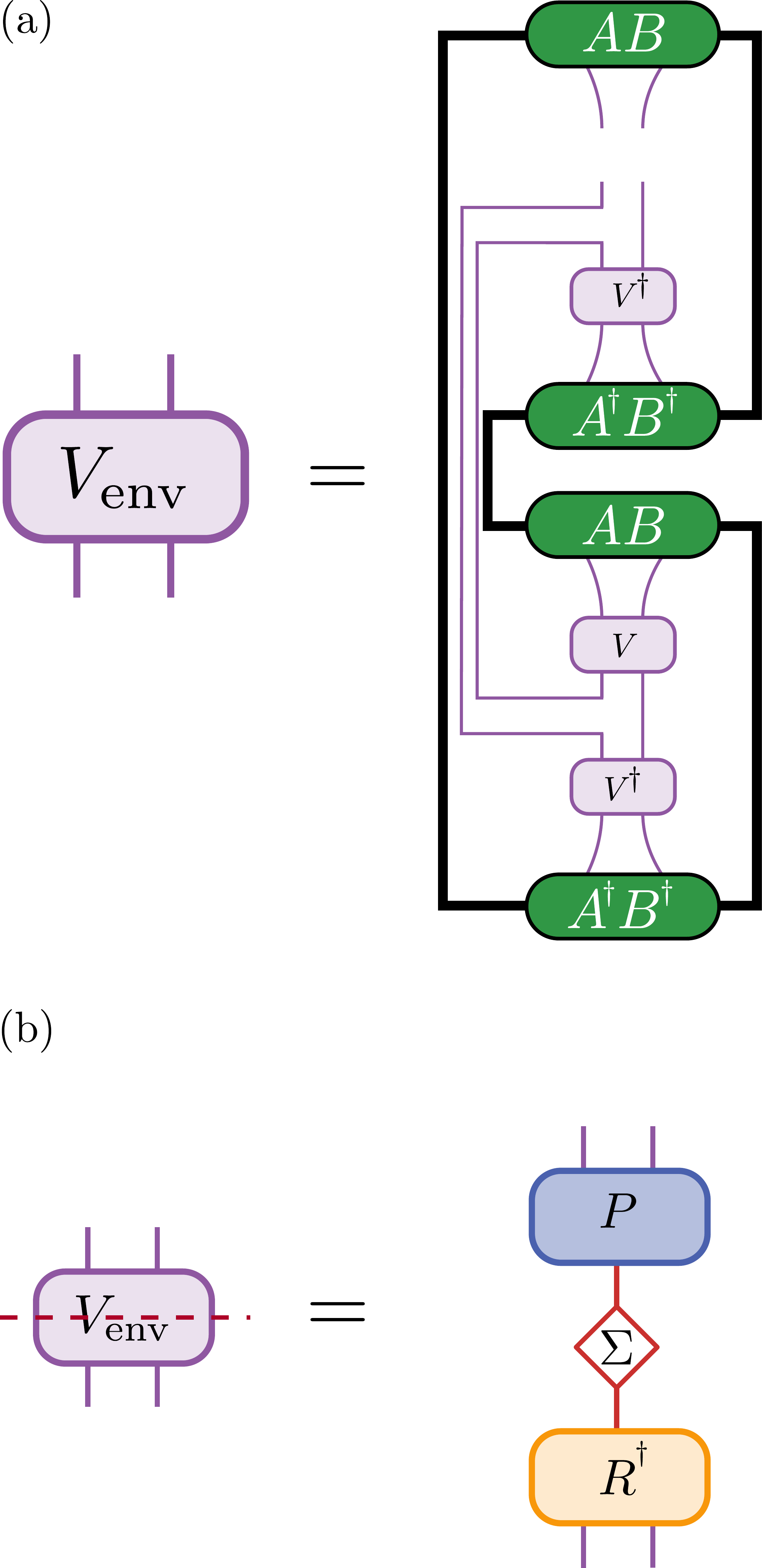}
    \caption{The EV algorithm for finding an isometry that minimizes the second-Renyi entropy consists of two steps: (a) construct the environment tensor, $V_\text{env}$; and (b) perform an SVD of $V_\text{env}$, with the isometric update given by $RP^{\dag}$. When $V$ is strictly unitary, alternative combinations of $P$ or $P^{\dag}$ with $R$ or $R^{\dag}$ also remain valid unitary updates and can therefore be used to reduce $S_\text{sr}$. Among the combinations tested, we find that setting $V_\text{env} = P^{\dag}R$ produces the greatest reduction in $S_\text{sr}$.}
    \label{fig:evenbly_vidal}
\end{figure}

Although $S_\text{ent}^{\alpha}$ offers flexibility in choosing the entropy functional as a function of $\alpha$, computing it demands an SVD. In Ref.~\onlinecite{Hauschild_2018}, by performing the tensor contraction as illustrated in Fig.~\ref{fig:benchmarking_are_sre}(c), the authors provide a workaround for computing the second Renyi entropy, $S_\text{sr} = S_\text{ent}^{\alpha=2}$, without the need for an explicit SVD. However, employing $S_\text{sr}$ as the objective function requires the singular values to be normalized, which is not generally true for any generic random tensor. An example of such a scenario is the case of the MPO where the Frobenius norm is generally not unity. This leads to an ill-defined $S_\text{sr}$. 

In Fig.~\ref{fig:second_renyi_entropy}, we evaluate the performance of different solvers from \textsf{Manopt.jl} using $S_\text{sr}$ as the objective function. The \texttt{Trust Regions} and $\texttt{Quasi Newton}$ solvers are among the fastest and also achieve the largest reductions in entropy as evidenced by the relative percentage decrease in the von Neumann entropy of the singular values, $\frac{\Delta S}{S_{i}}\%$. As with $S_\text{ent}^{\alpha}$, the solvers become relatively less effective at finding an isometry that disentangles, as $\chi_\text{max}$ increases. Furthermore, to assess whether the additional SVD required to compute $S_\text{ent}^{\alpha}$ incurs substantial overhead, we compare the performance of $S_\text{sr}$ with that of $S_\text{ent}^{\alpha=2}$ and also $S_\text{ent}^{\alpha=1}$. Here, we notice that for most solvers the additional SVD incurs negligible computational overhead.

\subsubsection{Profiling all disentangler algorithms\label{sec:pada}}

\begin{figure*}[t!]
    \centering
    \includegraphics[width=0.9\linewidth]{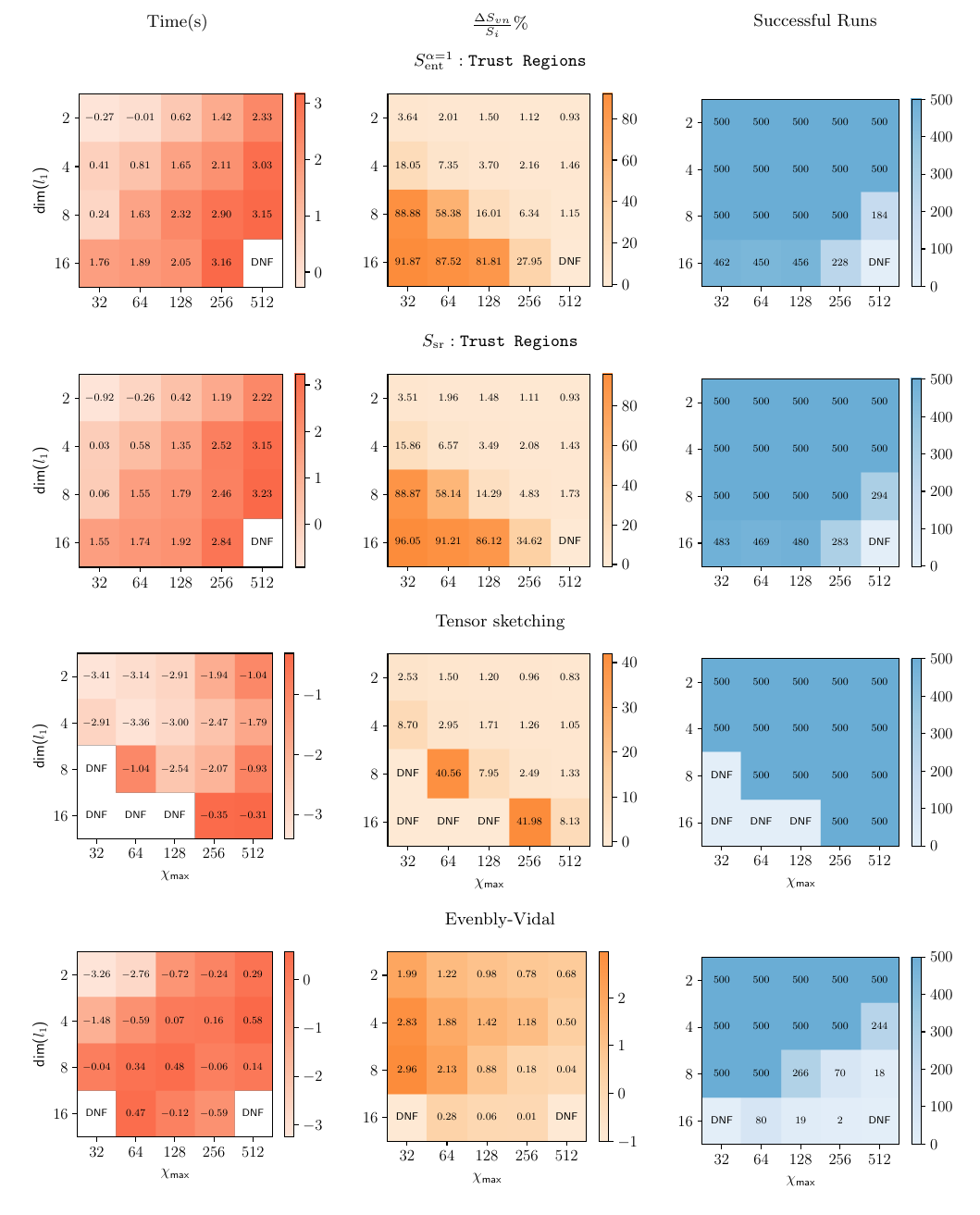}
    \caption{Performance characteristics of various disentangling algorithms. The input to the disentanglers is a random normalized four-index tensor with indices $(l_1, r_1, l_2, r_2)$. We set $\text{dim}(l_1) = \text{dim}(r_1) \in \{2, 4, 8, 16\}$; furthermore for each combination of $(l_1, r_1)$, we set $\text{dim}(l_2) = \text{dim}(r_2) \in \{2, 4, 8, 16\}$. The isometry acts on $(l_1, r_1)$ with $(l_2, r_2)$ as neighboring indices allowing the singular value rank $\chi_\text{max}$ to range from $2^5$ to $2^9$.  We record (left) average computation time on $\log$-scale, (middle) average relative percentage decrease in the von-Neumann entropy of the singular values, $\frac{\Delta S}{S_{i}}\%$, after optimization and (right) number of successful runs out of 500 unique random initializations. Riemannian disentanglers use the \texttt{Trust Regions} solver from $\textsf{Manopt.jl}$ for both objective functions, $S_\text{ent}^{\alpha=1}$ and $S_\text{sr}$.}
    \label{fig:bench_two_site}
\end{figure*}

Having profiled the performance of different Riemannian-based disentanglers for a particular size of isometries, we now broaden the analysis from Sec.~\ref{sec:rmbo} and compare the TS and EV algorithms introduced in Sec.~\ref{sec:disentangling_algos}. As outlined in Ref.~\onlinecite{Hauschild_2018}, we adapt the EV-based disentangler to the current scenario and obtain isometric updates from a decomposition of the environment tensor (see also Fig.~\ref{fig:evenbly_vidal}).  While the previous profiling restricted the isometry dimension to $2^2$ (with individual dimensions of 2), we now expand the scope to $k^2$ (individual dimension $k$). Consequently, the isometry search space comprises $k^2 \times k^2$ matrices for $k \in \{2, 4, 8, 16\}$. 

In Fig.~\ref{fig:bench_two_site}, we compare the performance of the disentanglers. For Riemannian disentanglers, we consider the \texttt{Trust Regions} solver with objective functions $S_\text{ent}^{\alpha=1}$ and $S_{sr}$. In terms of computation time, TS and EV algorithms are two orders of magnitude faster than the Riemannian disentanglers across all inputs. However, as indicated by the relative decrease $\frac{\Delta S_{\text{vn}}}{S_{i}}\%$, the Riemannian disentanglers excel at entropy reduction and thus achieve better disentanglement quality, albeit at a higher computational cost. Between the two objective functions, employing $S_\text{sr}$ is slightly advantageous, yielding shorter computation times and marginally better disentanglement than $S_\text{ent}^{\alpha=1}$. Notably, the Riemannian disentanglers can still be applied when the TS algorithm is ill-defined (i.e., $\chi_\text{max} < l_{1}r_{1}$, bottom left in Fig.~\ref{fig:bench_two_site}). Computation time and the percentage decrease in entropy are averaged over 500 random initializations of the four-index normalized tensors. Fig.~\ref{fig:bench_two_site} also reports number of successful runs out of 500 initializations. A run is successful if it finds an isometry within a 180-minute limit. At $\chi_\text{max}=512$ TS continues to performs well, while Riemannian and EV disentanglers fail to find an isometry within the stipulated time limit for dim$(l_1)\geq4$.

% \subsection{Disentangling quantum processes\label{sec:disentangling_qp}}

\subsection{State preparation circuits\label{sec:spc}}
\begin{figure}[t]
\includegraphics[width=0.9\linewidth]{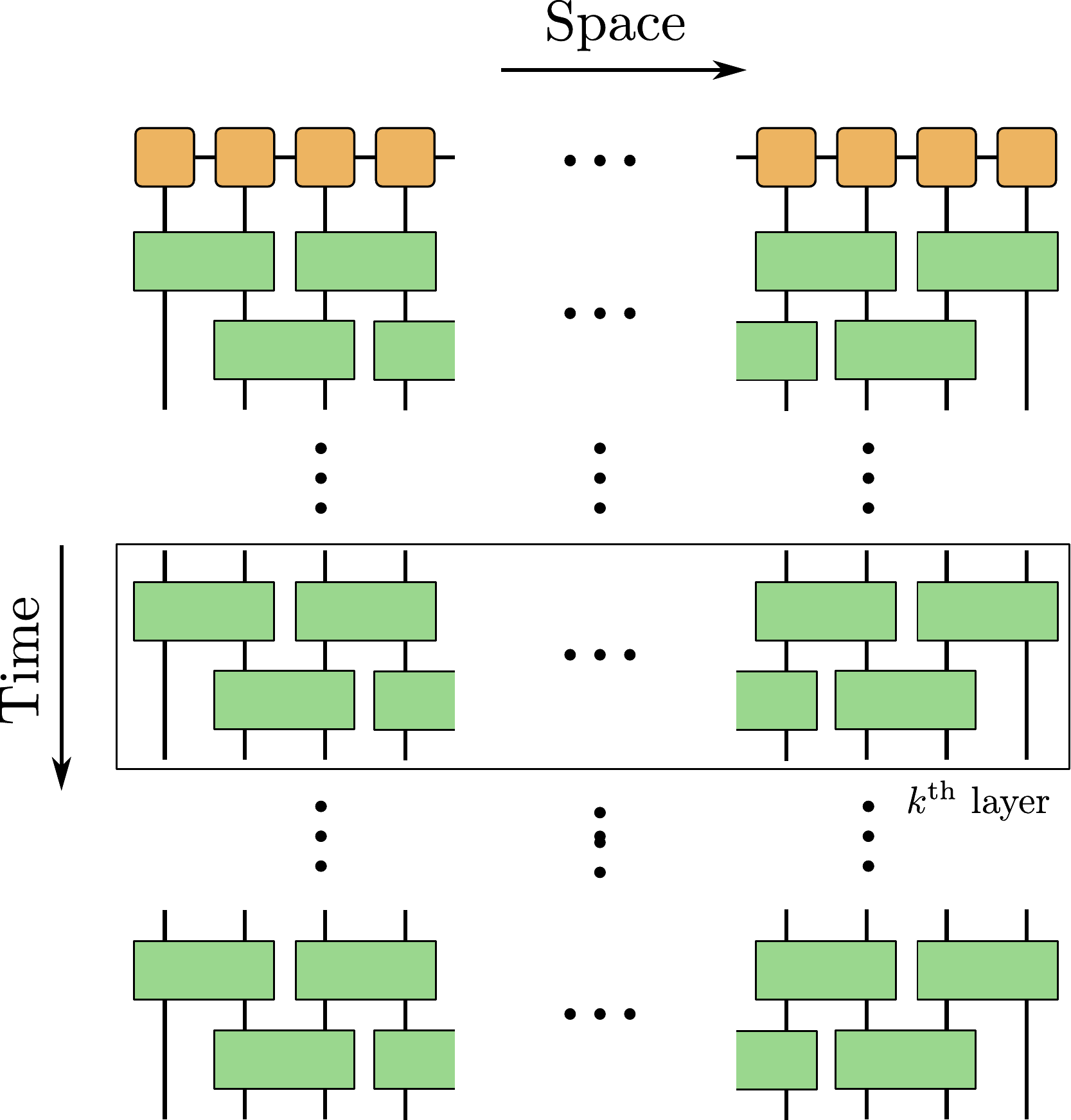}
\caption{Brick-wall circuit for disentangling an MPS. To profile disentangler performance, we apply a sequence of two-local unitaries that prune the coherent correlations of the MPS. Each layer consists of unitaries acting on pairs of qubits, with the total circuit depth equal to twice the number of layers.}
\label{fig:mps_disentangler}
\end{figure}

MPSs have emerged as valuable tools to represent many-body quantum states at scale. In this section, we begin by considering the MPS representation of well-known many-body Hamiltonian ground states. We then employ various disentangling algorithms to profile their performance in mapping the MPS representation of the ground state to a product state. This is of practical importance, as the adjoint of the disentangling circuit provides a compilation strategy for preparing the MPS ground state on a quantum computer~\cite{Ran_2020}. As a part of the benchmarking, we sequentially apply two-local unitaries to construct a brick-wall disentangling circuit, as shown in Fig.~\ref{fig:mps_disentangler}. 

We assess the performance of different algorithms using 100 different initializations (Alg.~\ref{alg:ropt-routine}, step 4)  to the optimizer. We record the minimum layer count $n_{\text{layers}}^{\text{min}}$ (equal to twice the circuit depth) and its corresponding computation time, as well as the minimum disentangling time and its corresponding layer count $n_\text{layers}$. Furthermore, we report the average layer count and average disentangling time over successful runs. We define a run as successful if $\chi_{i}=1$ for all $i$, signaling a product state. Finally, we cap the maximum layer count at $n_\text{layers}^\text{max} = 100$ and set a 180-minute compute-time limit. If either limit is reached, the computation is terminated and recorded as unsuccessful. 

\subsubsection{Ground states of Transverse Field Ising Model (TFIM) for different system sizes\label{sec:tfim_gs}}

We begin by considering the ground states of the transverse-field Ising model (TFIM), with Hamiltonian 
\begin{equation}\label{eq:ising_ham}
H_{\text{TFIM}} = J\sum\limits_{i=1}^{N-1}S_{z}^{i}S_{z}^{i+1} - h_{x}\sum\limits_{j=1}^{N}S_{x}^{j}
\end{equation}
where $S_{z}, S_{x}$ are spin-$\frac{1}{2}$ operators related to the Pauli matrices as $S_{z} = \sigma_{z}/2$, $S_{x} = \sigma_{x}/2$, with $\sigma_{z} = \begin{pmatrix} 1 & 0 \\ 0 & -1\end{pmatrix}$, $\sigma_{x} = \begin{pmatrix} 0 & 1 \\ 1 & 0\end{pmatrix}$. We compute the ground states using the density matrix renormalization group (DMRG) algorithm implemented in \textsf{ITensors.jl}~\cite{Matthew_2022}, setting $\frac{J}{h_{x}}=4$. We then disentangle the resulting MPS using brick-wall-structured disentangling isometries. 

\begin{figure*}[t]
\includegraphics[width=0.9\linewidth]{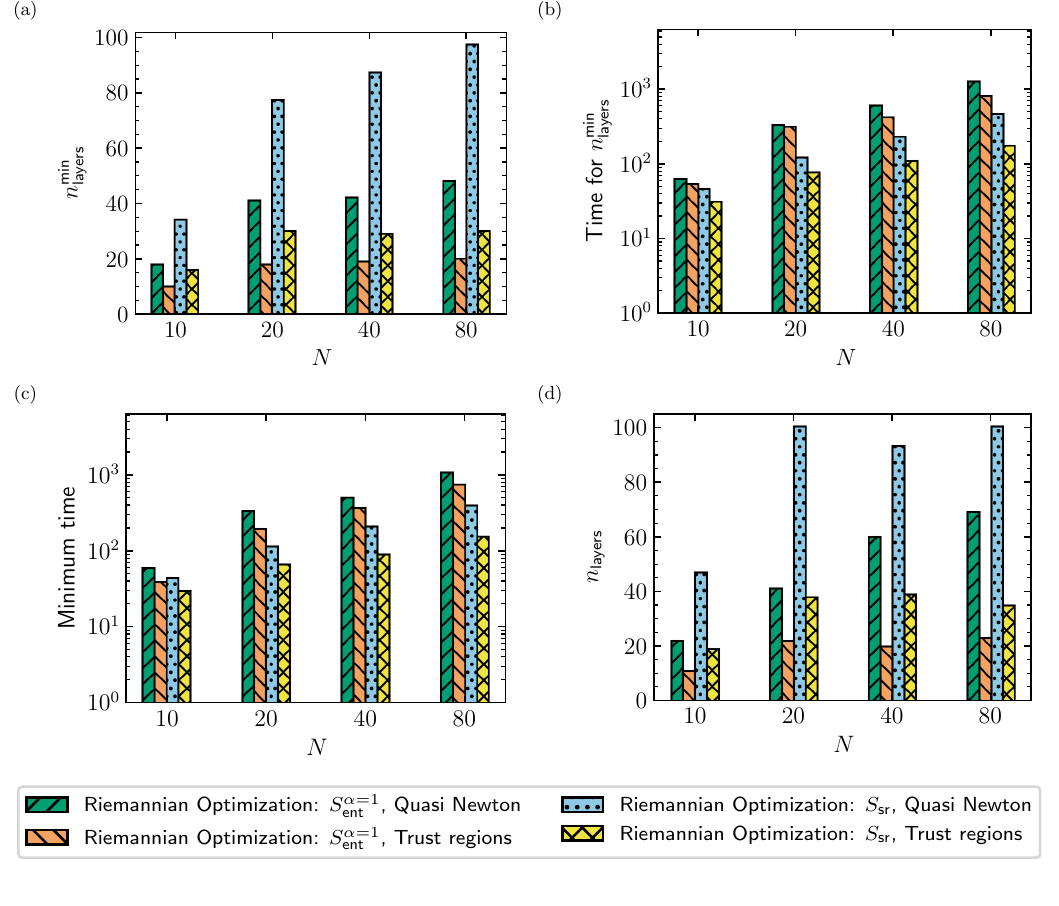}
\caption{Performance characteristics of the Riemannian disentanglers applied to MPS ground states of the spin-$\frac{1}{2}$ TFIM Hamiltonian defined on a 1D chain of $N$ spins for $N \in \{10, 20, 40, 80\}$. (a) Minimum number of layers required to disentangle the MPS, (b) the computation time for the minimum layer count, (c) the minimum computation time and (d) the layer count corresponding to the minimum computation needed to disentangle the MPS ground states as a function of the system size, $N$.}
\label{fig:tfim_N_bar}
\end{figure*}

In this setting, for $N$ sites with $N \in \{10,20,40, 80\}$, the TS and EV algorithms are unable to completely disentangle the MPS at any of the system sizes. However, the Riemannian disentanglers (with \texttt{Quasi Newton} and \texttt{Trust Regions} as the solvers) consistently disentangle the MPS. Fig.~\ref{fig:tfim_N_bar} illustrates,  as a function of system size, the performance characteristics of the best performing random instances for different Riemannian disentanglers. 

For the Riemannian disentanglers, the minimum layer count $n_\text{layers}^\text{min}$ does not necessarily correspond to the minimum computation time and vice versa, revealing a space-time tradeoff between the circuit depth and computation time. As seen in Fig.~\ref{fig:tfim_N_bar} panel (c), employing the second Renyi entropy $S_\text{sr}$ as the objective function yields shorter computation times compared to using $S_\text{ent}^{\alpha=1}$ as a cost function. % By contrast, $S_\text{ent}^{\alpha=1}$ requires fewer disentangling layers to map the initial MPS to a random product MPS. 
Irrespective of the objective function, the \texttt{Trust Regions} solver outperforms the \texttt{Quasi Newton} solver by disentangling with fewer layers and shorter computation times. To summarize, for preparing TFIM ground states, pairing $S_\text{ent}^{\alpha=1}$ with $\texttt{Trust Regions}$ minimizes the layer count, whereas pairing $S_\text{sr}$ with \texttt{Trust Regions} minimizes computation time.

\begin{figure*}[t]
\includegraphics[width=\linewidth]{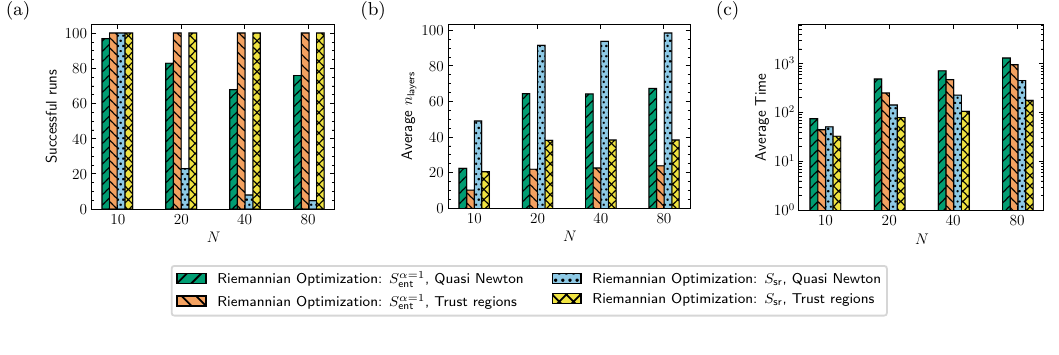}
\caption{Sensitivity of different solvers to initialization when disentangling the MPS representation of spin-$\frac{1}{2}$ TFIM ground states. (a) Number of successful runs, defined as initializations that converge to a random product state (completely disentangling the MPS representation of the ground state within the stipulated computation-time and layer-count limits); average (b) layer count and (c) computation time required for disentangling as a function of the system size $N$ (averaged over successful runs).}
\label{fig:tfim_N_bar_avg}
\end{figure*}

\begin{figure*}[t]
\includegraphics[width=\linewidth]{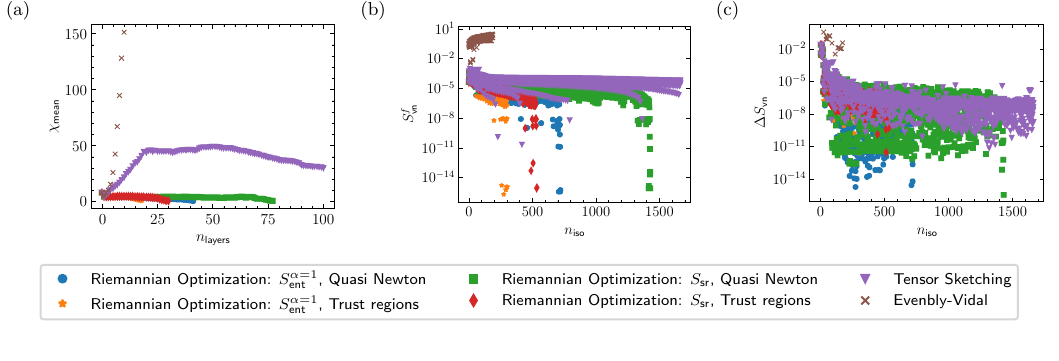}
\caption{Scaling of disentanglement metrics: (a) $\chi_\text{mean}$, the average virtual bond dimension versus the number of layers $n_\text{layers}$; (b) $S_\text{vn}^{f}$, the von-Neumann entropy of the singular values post-optimization; and (c) $\Delta S_\text{vn}$, the difference in von-Neumann entropy before and after optimization versus the number of applied isometries $n_\text{iso}$. We evaluate the performance of disentanglers in disentangling the MPS representation of the ground state for a system size of $N=20$ spins. For TS and EV disentangling algorithms, $\chi_\text{mean}$ increases with the number of disentangling layers $n_\text{layers}$. Consequently, the post-optimization entropy $S_\text{vn}^{f}$ converges to a constant as $n_\text{iso}$ increases, as indicated by the invariance of $\Delta S_\text{vn}$ with respect to $n_\text{iso}$. This suggests that entropy reduction is accompanied by decompression of the MPS representation (increase in $\chi$), creating a computational bottleneck that prevents further disentanglement.}
\label{fig:tfim_N_lin}
\end{figure*}

% Mention that quasi-netwon gets stuck in local minima for large N?
The earlier results reflected the best performance of disentanglers in terms of minimum layer count and computational time across 100 unique random initializations. In Fig.~\ref{fig:tfim_N_bar_avg} panels (a), (b), and (c), we report the number of converged runs, the average number of disentangling layers, and the mean computation time over these 100 runs, respectively. In the optimization routine, the solver may become trapped in a local minimum for a given initialization. To mitigate such effects, we compare the rank of the singular values and associated entropy before and after optimization. If the rank and entropy remain unchanged, we repeat the disentangling routine at those sites by changing the retraction from \texttt{Polar retraction} (default setting) to \texttt{QR retraction}. For both objective functions, the \texttt{Trust Regions} solver achieves 100\% convergence, indicating greater reliability across initializations. Conversely, the \texttt{Quasi Newton} solver with $S_\text{sr}$ exhibits a declining convergence rate as system size increases. This decline is associated with the solver becoming trapped in a local minimum at larger system sizes, despite changing the retraction method. The average layer counts and computation times follow the same trends as the best-performance results. Again, a space-time tradeoff persists. Deploying the \texttt{Trust Regions} solver with $S_\text{ent}^{\alpha=1}$ minimizes the number of required disentangling layers, whereas pairing \texttt{Trust Regions} with $S_\text{sr}$ achieves the lowest computation times among all evaluated configurations. 

% paragraph below should describe lessons learned, that Disentanglers.jl quick prototyping enabled, about solvers and cost functions' interplay in the difficult task of many-body disentangling. 
These results highlight the versatility of the $\textsf{Disentanglers.jl}$ package in quickly prototyping and analyzing the interplay between the different objective functions and the different solvers from \textsf{Manopt.jl}, see ~\bibnote{The "Integrating new objective functions" section of the documentation outlines how to integrate the fidelity, $|\braket{\psi}{\phi}|^2$, between two wavefunctions, $\ket{\psi}$ and $\ket{\phi}$, as an objective function for different Riemannian solvers.}.

% This result is counterintuitive: one might expect the SVD-based objective function ($S_\text{ent}^{\alpha=1}$) to be more numerically unstable than the SVD-free objective function ($S_\text{sr}$), and therefore we expected it to yield fewer successful runs. However, $S_\text{ent}^{\alpha=1}$ proves more robust and achieves better convergence than $S_\text{sr}$. 

\begin{figure*}[t]
\includegraphics[width=0.9\linewidth]{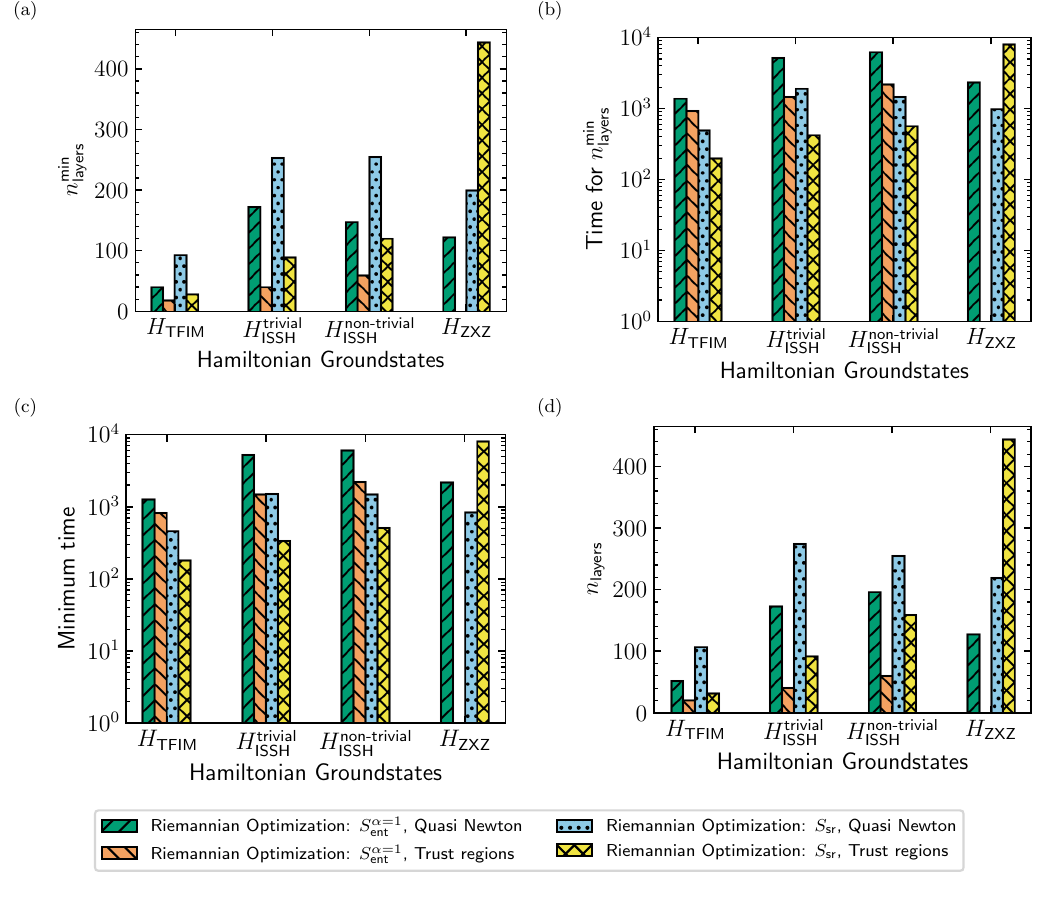}
\caption{Performance of Riemannian disentanglers applied to MPS ground states of the TFIM Hamiltonian ($H_\text{TFIM}$), the interacting SSH Hamiltonian ($H_\text{ISSH}$), and the perturbed cluster state Hamiltonian $H_\text{ZXZ}$, all defined on a 1D chain of $N=100$ spins. We consider MPS ground states in the antiferromagnetic phase of $H_\text{TFIM}$, the trivial and non-trivial SPT phases of $H_\text{ISSH}$ (denoted by $H_\text{ISSH}^{\text{trivial}}$ and $H_\text{ISSH}^{\text{non-trivial}}$, respectively), and the SPT phase of $H_\text{ZXZ}$. (a) Minimum number of layers required to disentangle the different ground states, (b) the computation time corresponding to the minimum layer count, (c) the minimum computation time required for disentangling, and (d) the layer count corresponding to the minimum computation time.}
\label{fig:diff_ham_bar}
\end{figure*}

\begin{figure*}[t]
\includegraphics[width=\linewidth]{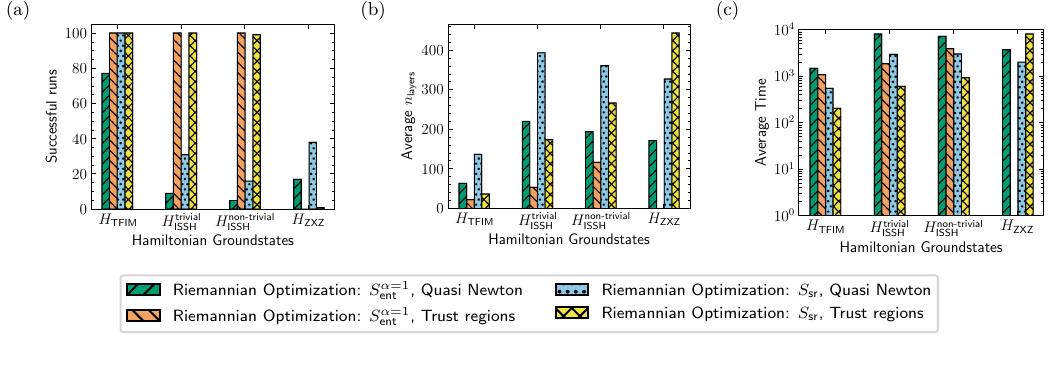}
\caption{Sensitivity of Riemannian disentanglers to solver initializations when disentangling the MPS representations of ground states corresponding to different Hamiltonians. (a) Number of initializations that successfully disentangle a given ground state, (b) the average layer count, and (c) the average computation time required for disentangling (with both (b) and (c) averaged over successful runs).}
\label{fig:diff_ham_bar_avg}
\end{figure*}

We now investigate the possible bottlenecks limiting the performance of TS and EV algorithms. To this end, Fig.~\ref{fig:tfim_N_lin} presents the von-Neumann entropy ($S_\text{vn}^{f}$) of the singular values after optimization and the difference in entropy ($\Delta S_\text{vn}$) of the singular values before and after optimization. Both metrics indicate that while TS and EV disentanglers reduce entropy, they simultaneously increase the virtual bond dimension, as quantified by $\chi_\text{mean}$ (the average virtual bond dimension). That is, successive applications of disentangling isometries reduce entropy at the expense of inflating the bond dimension creating a computational bottleneck. This growth in the bond dimension while disentangling tensor network representations has also been reported in previous studies~\cite{Hauschild_2018, Jamadagni_2026}. Conversely, in this particular scenario Riemannian disentanglers decrease both entropy and overall $\chi$. However, previous work by the authors~\cite{Jamadagni_2026} suggests that Riemannian disentanglers might not be entirely immune to this bottleneck. We also emphasize that the local environment-based EV algorithm implemented in the current context performs sub-optimally. Alternative strategies that compute the entire environment could yield more expressive isometries capable of simultaneously reducing both entropy and $\chi$~\cite{Gibbs_2025}. Given these computational bottlenecks, we drop the TS and EV-based disentangling algorithms from subsequent analyses, restricting our focus to Riemannian disentanglers.

\subsubsection{Ground states of different qubit Hamiltonians}
% We now evaluate the performance of the disentangling algorithms in handling various entangled states. We consider MPS representations of the ground states of several Hamiltonians defined on a 1D open spin chain. 
Alongside the TFIM ground state discussed earlier (see Sec.~\ref{sec:tfim_gs}), we also consider the ground states of the interacting Su–Schrieffer–Heeger (SSH) Hamiltonian, $H_\text{ISSH}$, and the perturbed cluster state Hamiltonian, $H_\text{ZXZ}$, given by

\begin{equation}
\label{eq:issh}
\begin{aligned}
H_\text{ISSH} &= \frac{v}{2}(\sum\limits_{i=1}^{N/2}\sigma_{x}^{2i-1}\sigma_{x}^{2i} + \sigma_{y}^{2i-1}\sigma_{y}^{2i} + \delta \sigma_{z}^{2i-1}\sigma_{z}^{2i}) \\
 &+\frac{w}{2}(\sum\limits_{i=1}^{N/2-1}\sigma_{x}^{2i}\sigma_{x}^{2i+1} + \sigma_{y}^{2i}\sigma_{y}^{2i+1} + \delta \sigma_{z}^{2i}\sigma_{z}^{2i+1})
\end{aligned}
\end{equation}

\begin{equation}
H_\text{ZXZ} = \sum\limits_{i=1}^{N-2}\sigma_{z}^{i}\sigma_{x}^{i+1}\sigma_{z}^{i+2} - h_{x}\sum\limits_{j=1}^{N}\sigma_{x}^{j}
\label{eq:csh}
\end{equation}

where $\sigma_{x}$ and $\sigma_{z}$ are the Pauli-X and Z operators as introduced earlier. Both Hamiltonians host symmetry protected topological (SPT) phases with short range entangled ground states~\cite{Wen_2017}. In particular, the interacting SSH model hosts trivial and non-trivial SPT phases in the limits of $w \rightarrow 0$ and $v \rightarrow 0$, respectively, and an antiferromagnetic phase as $\delta \rightarrow \infty$~\cite{Elben_2020, Jamadagni_2022}. Similarly, $H_\text{ZXZ}$ hosts a non-trivial SPT phase in the limit of $h_{x} \rightarrow 0$~\cite{Son_2011, Cong_2019}. We benchmark the disentanglers using ground states on a chain of $N=100$ spins in the following regimes: (a) $H_\text{TFIM}$: $J/h_{x}=5$; (b) $H_\text{ISSH}^{\text{trivial}}$ at $v = 1$, $w=0.1$, and $\delta=0.1$; (c) $H_\text{ISSH}^{\text{non-trivial}}$ at $v = 0.1$, $w=1$, $\delta=0.1$ (which is non-trivial due to entangled edge modes); and (d) $H_\text{ZXZ}$ at $h_x = 0.1$. Finally, we set the benchmarking criteria to terminate at a maximum layer count of $n_\text{layers}^\text{max} = 500$ (increased from the previous limit of 100) and a computational time limit of 180 minutes.

Consistent with prior findings, we observe a space-time tradeoff: the fastest among the solvers does not necessarily produce the shallowest circuit, and vice versa (see Fig.~\ref{fig:diff_ham_bar}). However, the solver trends for disentangling the $H_\text{TFIM}$ and $H_\text{ISSH}$ ground states differ starkly from those for the $H_\text{ZXZ}$ ground state. For the $H_\text{ZXZ}$ ground state, the $\texttt{Quasi Newton}$ solver outperforms the \texttt{Trust Regions} solver irrespective of the objective function, achieving both fewer disentangling layers and shorter computation times. Furthermore, of the two objective functions, $S_\text{ent}^{\alpha=1}$ minimizes the layer count, whereas $S_\text{sr}$ has shorter computation times. The averaged results in Fig.~\ref{fig:diff_ham_bar_avg} reveal that the combination of \texttt{Trust Regions} and $S_\text{ent}^{\alpha=1}$ —which is highly efficient for $H_\text{TFIM}$ and $H_\text{ISSH}$—fails completely for $H_\text{ZXZ}$. Moreover, fewer runs succeed when disentangling the $H_\text{ZXZ}$ ground state in comparison to disentangling $H_\text{TFIM}$ and $H_\text{ISSH}$ ground states, indicating the former remains highly sensitive to initialization. Strikingly, the \texttt{Trust Regions} solver largely underperforms in disentangling the ground state of the $H_\text{ISSH}$ Hamiltonian regardless of the chosen objective function. Finally, the qualitative trends in minimum computation time and minimum layer count from Fig.~\ref{fig:diff_ham_bar} remain robust under averaging, as shown in Fig.~\ref{fig:diff_ham_bar_avg}.

\subsubsection{Ground states of different qudit perturbed Ising Hamiltonians}

\begin{figure*}[t]
\includegraphics[width=0.9\linewidth]{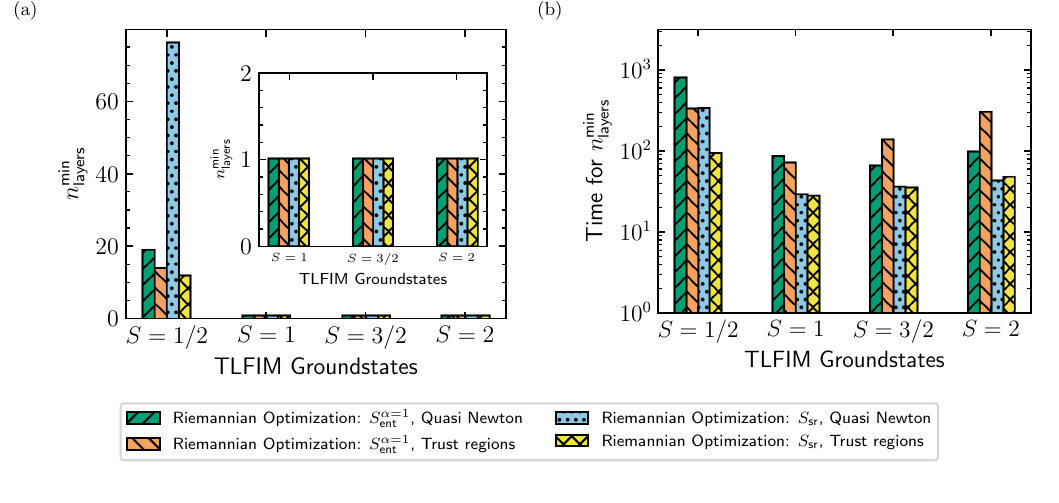}
\caption{Performance of Riemannian disentanglers applied to MPS representations of ground states corresponding to the $H_\text{TLFIM}$ Hamiltonian on a 1D chain of $N=100$ sites, for spin-$S$ systems with $S\in\{\frac{1}{2}$, $1$, $\frac{3}{2}$, $2$\} (equivalently $d$-dimensional qudit systems with $d = 2S + 1$). (a) Minimum number of layers, ($n_{\text{layers}}^{\text{min}}$) required to disentangle the MPS representations, and (b) the corresponding time required to reach the minimum layer count. For $d > 2$, a single disentangling layer suffices (corresponding to a depth-two qudit circuit) to map the ground state to a product state.}
\label{fig:tfim_qudit_bar}
\end{figure*}

\begin{figure*}[t]
\includegraphics[width=\linewidth]{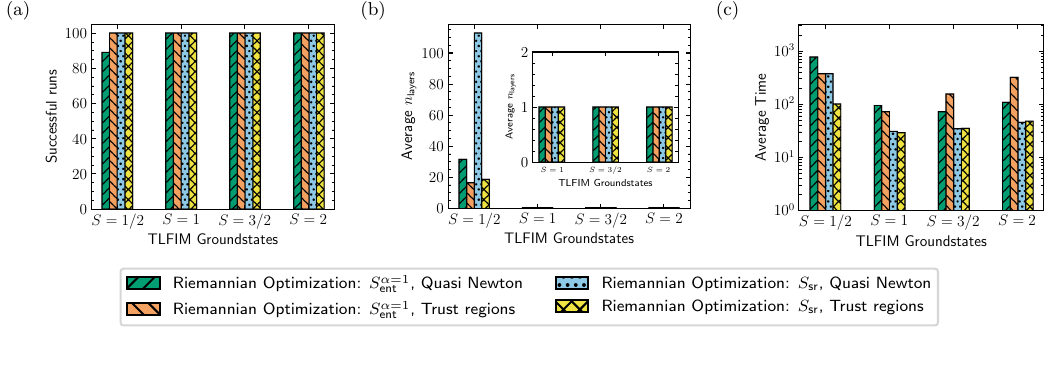}
\caption{(a) Number of successful disentangling runs for Riemannian disentanglers applied to different qudit-TLFIM ground states. (b) Average number of layers required for disentangling (note that for higher-qudit Hamiltonians a single layer suffices for every initialization). (c) Average computation time required for disentangling the qudit MPS ground state representations.}
\label{fig:tfim_qudit_bar_avg}
\end{figure*}

To highlight the generality of \textsf{Disentanglers.jl} away from qubit models, we evaluate the performance of the Riemannian disentanglers in disentangling the ground states of various qudit Hamiltonians. To benchmark the solvers, we consider the transverse-field Ising model with a longitudinal field ($H_\text{TLFIM}$) on a spin chain consisting of $N=100$ qudits, each with local Hilbert-space dimension $d$ (so the total Hilbert-space dimension is $d^N$), as defined in % Eq.~\ref{eq:tlfim}
\begin{equation}
\label{eq:tlfim}
H_{\text{TLFIM}} = J\sum\limits_{i=1}^{N-1}S_{z}^{i}S_{z}^{i+1} - h_{x}\sum\limits_{j=1}^{N}S_{x}^{j} - h_{z}\sum\limits_{k=1}^{N}S_{z}^{k},
\end{equation}
where $S_{z}$ and $S_{x}$ are spin operators for local spin $S\in \{\frac{1}{2}, 1, \frac{3}{2}, 2\}$, corresponding to local dimensions $d \in \{2, 3, 4, 5\}$, respectively. For benchmarking, we disentangle the ground states of the Hamiltonian at $\frac{J}{h} = 5$, setting $h_{x} = h_{z} = h$.

Fig.~\ref{fig:tfim_qudit_bar} shows that, except for $S=\frac{1}{2}$, the qudit ground states can be disentangled using a single layer (depth-two circuits). A possible explanation for this is that increasing the qudit dimension enlarges the isometric search space: the disentangling isometries are represented by $(d^2 \times d^2)$ matrices and therefore have greater expressive capacity and, consequently, greater disentangling power. Meanwhile, the maximum bond dimension of the MPS representations remains similar across the different qudit ground states, so only one disentangling layer is required. In terms of computation time, $S_\text{sr}$ as the objective function yields shorter computation times than $S_\text{ent}^{\alpha=1}$, irrespective of the solver.
% This works because, despite the larger d-dimension, the ground states remain low-rank in terms of the bond dimension. Then, for large $d$, a few sweeps can rapidly reduce this constant chi to 1.  The sweeps have more "disentangling power" in terms of chi reduction but the same chi to begin with. 

From Fig.~\ref{fig:tfim_qudit_bar_avg}, the averaged results indicate that the combination of the \texttt{Quasi Newton} solver and $S_\text{ent}^{\alpha=1}$ as the objective function remains sensitive to initialization, whereas all other solver-objective combinations are robust. Furthermore, the best-case qualitative trends also hold in the averaged results.

\subsection{Unitary circuit compression\label{sec:mpod}}

\begin{figure*}[t]
\includegraphics[width=\linewidth]{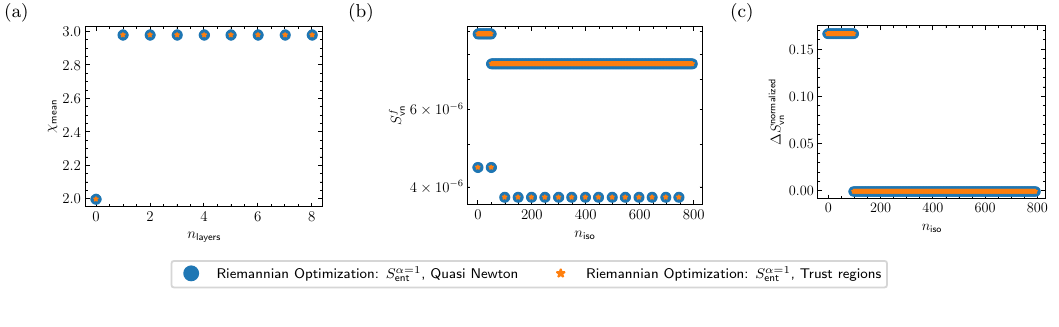}
\caption{Disentangling the MPO encoding the second-order Trotter dynamics of the $N=100$-site TLFIM Hamiltonian for a total time of $T=0.2$ and step size $\Delta t = 0.01$ (20 time steps) using the Riemannian disentangler with $S_\text{ent}^{\alpha=1}$ as the objective function. (a) The average bond dimension of the MPO as a function of the number of disentangling layers, where saturation above 1 indicates incomplete disentangling; (b) the von Neumann entropy of the normalized singular values post optimization ($S_\text{vn}^{f}$), which decreases and converges to a value on the order of $\sim 10^{-6}$  as the number of applied isometries ($n_\text{iso}$) increases; and (c) the near-zero change in entropy before and after optimization ($\Delta S_\text{vn}^\text{normalized}$), indicating that the singular-value spectrum remains unchanged by the isometries after a single sweep through the chain.}
\label{fig:trotter_tfim_ts_20}
\end{figure*}

\begin{figure*}[t]
\includegraphics[width=\linewidth]{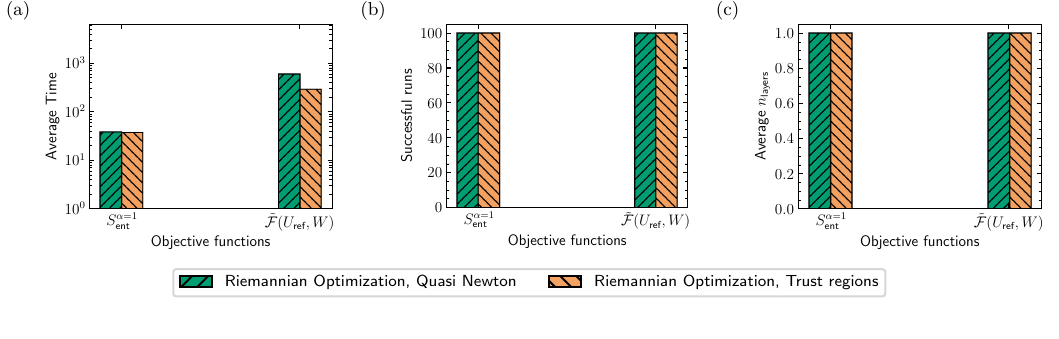}
\caption{Comparison of Riemannian disentangler performance using different objective functions: entropy-based $S_\text{ent}^{\alpha=1}$ and the normalized Frobenius norm distance, $\tilde{\mathcal{F}}(U_\text{ref}, W)$, in disentangling the MPO encoding the second-order Trotter dynamics of the $N=100$-site TLFIM Hamiltonian for a total time of $T=0.1$ and step size $\Delta t = 0.01$ (10 time steps). (a) The average computation time for disentangling MPO with each objective function; (b) initialization robustness, where all initializations successfully disentangle the MPO for both objective functions; and (c) the requirement of a single disentangling layer for termination in order to fairly compare the performance of the two objective functions.}
\label{fig:trotter_tfim_ts_10}
\end{figure*}
Tensor network representations have also been employed to efficiently encode quantum dynamics, with matrix product operators (MPOs) being one such representation. 
% needs citations
Employing disentangling strategies on MPOs provides a means to further compress their representation. In a quantum-circuit representation, MPO compression can reduce the circuit depth, implying that disentangling leads to shallower quantum circuits. In this section, we benchmark the different disentanglers for their ability to compress MPOs that encode Trotter dynamics of several Hamiltonians. To this end, we apply the disentangling algorithms to identify unitaries that compress these MPOs, thereby exploring the existence of shallow circuits that can approximate the evolution.

We review the key steps in generating an MPO that encodes the dynamics of a 2-local Hamiltonian, $H = \sum\limits_{i=1}^{N-1}h_{(i,i+1)}$. To approximate the time evolution generated by the Hamiltonian $H$, we consider the second-order Trotter formula, wherein the dynamics for a total evolution time $T$ are split into $n$ time steps of size $\Delta t$, such that $T=n\Delta t$. Each time step consists of applying two-local unitaries, $U_{(i, i+1)} = e^{-ih_{(i,i+1)}\Delta t / 2}$, sequentially over all two-qubit pairs first in the forward direction and then in reverse. This second-order product formula has a global error that scales quadratically with the time step~\cite{Vidal_2004}. To construct an MPO approximating the time-evolution operator over $T$, we initialize a product MPO with an identity operator $\mathds{1}$ at every site and sequentially apply the two-body unitaries, $U_{(i,i+1)}$, to the initial MPO.

\begin{figure*}[t]
\includegraphics[width=\linewidth]{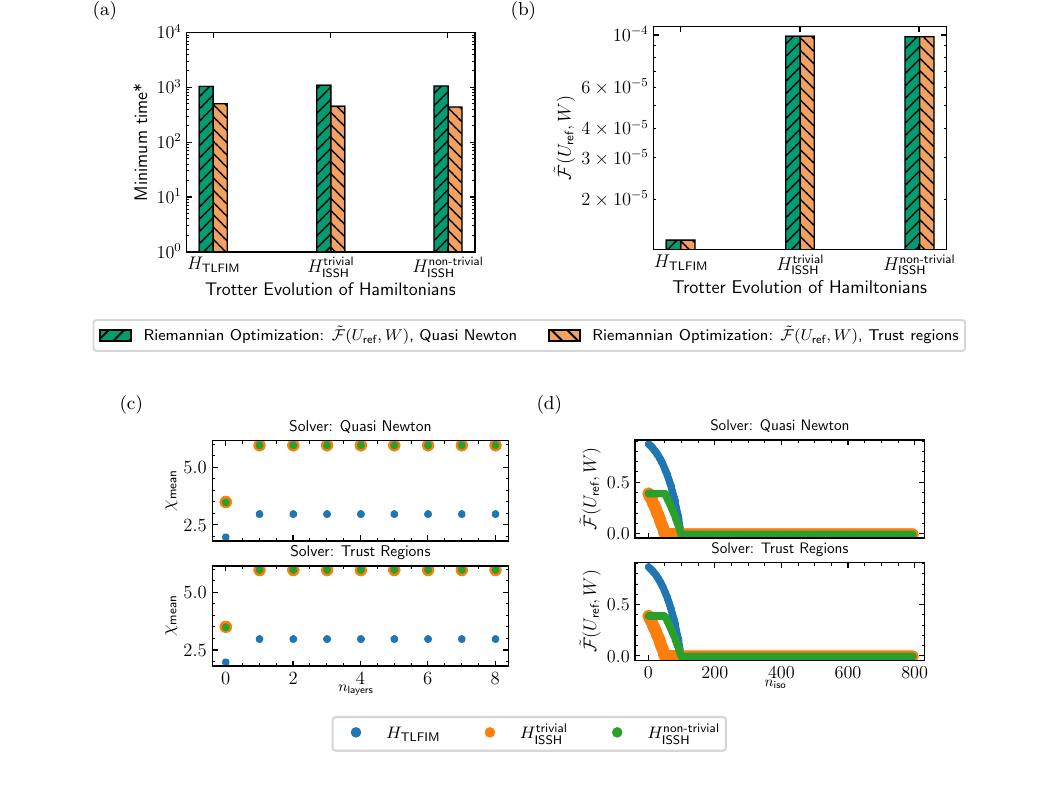}
\caption{Performance characteristics of the Riemannian disentanglers applied to MPOs encoding the second-order Trotter dynamics ($T=0.2$, $\Delta t =0.01$, 20 time steps) of the $N=100$-site TLFIM Hamiltonian, $H_\text{TLFIM}$, and the interacting SSH Hamiltonians ($H_\text{ISSH}^\text{trivial}$ and $H_\text{ISSH}^{\text{non-trivial}}$, representing the trivial and non-trivial SPT phases, respectively). We fix the objective function to be the normalized Frobenius norm distance, $\tilde{\mathcal{F}}(U_\text{ref}, W)$. The data presented corresponds to the initialization requiring the shortest computation time among 100 independent runs. (a) The minimum computation time required to disentangle the different MPO representations (where $^{*}$ indicates the time taken by the first layer, since subsequent isometries do not alter the objective function); (b) the final value of the objective function $\tilde{\mathcal{F}}(U_\text{ref}, W)$ after $n_\text{layers}=8$ disentangling layers; (c) the average MPO bond dimension ($\chi_\text{mean}$) as a function of the number of disentangling layers ($n_\text{layers}$), which saturates above one, indicating that disentangling is incomplete; and (d) the distance measure $\tilde{\mathcal{F}}(U_\text{ref}, W)$ as a function of the number of applied isometries ($n_\text{iso}$), which remains unchanged after the first layer.}
\label{fig:trotter_ham_ts_20}
\end{figure*}
For Riemannian disentanglers, of the two objective functions $S_\text{ent}^{\alpha=1}$ and $S_\text{sr}$, we are constrained to employ the former. This is because evaluating $S_\text{sr}$ requires normalized singular values by construction. While this condition is naturally satisfied for MPSs due to their localized norm, it is not guaranteed for MPOs, which do not inherently respect the $L_2$-norm or positivity constraints. Therefore, in the upcoming analysis involving MPOs, we characterize the performance of the Riemannian disentanglers using $S_\text{ent}^{\alpha=1}$ as the objective function. Furthermore, the singular values are normalized locally for entropy evaluation during the optimization; they remain unnormalized throughout the remainder of the algorithm.% , for instance, after applying the optimal isometry.

We now characterize the performance of the Riemannian disentanglers based on their ability to disentangle MPOs that encode the Trotter dynamics of various Hamiltonians across different evolution times.

\subsubsection{Compressing Trotterized TLFIM dynamics\label{sec:tfim_dyn_t_20}}

We begin by considering the MPO encoding the Trotterized dynamics of the TLFIM model for an evolution time $T=0.2$ with step size $\Delta t = 0.01$. The corresponding two-local unitaries are given by $U_{(i, i+1)} =e^{-i(h_{(i, i+1)})\Delta t}$, where the local Hamiltonian is $h_{(i, i+1)} = J\sigma_{z}^{i}\sigma_{z}^{i+1} + h_x\sigma_{x}^{i} + h_z\sigma_{z}^{i}$ with $h/J = 0.1$ and $h_{x} = h_{z} = h$. Following the protocol established for state preparation (see Sec.~\ref{sec:spc}), we employ the Riemannian disentanglers to find brickwall-layered unitaries that disentangle the MPO. As shown in Fig.~\ref{fig:trotter_tfim_ts_20}, the optimizer reduces the entropy associated with the singular values, as evidenced by the von Neumann entropy ($S_\text{vn}^{f}$) of the final normalized singular values converges to a value on the order of $10^{-6}$. However, after a single sweep, the change in entropy calculated from the normalized singular values ($\Delta S_\text{vn}^\text{normalized}$) before and after optimization is almost zero, while the averaged virtual bond dimension ($\chi_\text{mean}$) remains greater than one. This implies that the optimizer plateaus at $\chi_\text{mean} > 1$, thereby resulting in a non-product MPO. In a more practical setting, a $\chi_\text{mean}$ value that deviates from unity implies that the resulting brickwall-layered isometries are insufficient for compiling the MPO onto a quantum device, as the final pruned representation is not a product MPO.

To mitigate this bottleneck and improve the practical utility of the disentangling protocol, we introduce a distance-based objective function: the normalized Frobenius norm distance $\mathcal{\tilde{F}}(U_\text{ref}, W)$, defined as~\cite{Le_2025} 
\begin{equation}
\begin{aligned}
\mathcal{\tilde{F}}(U_\text{ref}, W) &=  \frac{1}{2d}||U_{\text{ref}} - W||_{F}^{2} \\
                                     &= 1 - \frac{1}{d}\text{Re}\Tr(U_\text{ref}^{\dag}W),
\end{aligned}
\end{equation}
where $W$ is the unitary that acts on $U_\text{ref}$ to disentangle it, with $d=2^N$ ($N$ is the system size). As this distance-based objective function involves computing the trace of the MPO representation, each update incorporates non-local information. In contrast, the entropy-based objective function is strictly two-local and therefore remains completely agnostic to the rest of the MPO. 

We now assess and compare the performance of the Riemannian disentanglers using two different objective functions: the entropy-based $S_\text{ent}^{\alpha=1}$ and the distance-based $\mathcal{\tilde{F}}(U_{\text{ref}}, W)$. Having observed that disentangling the Trotterized dynamics of the TLFIM for a total time of $T=0.2$ using $S_\text{ent}^{\alpha=1}$ results in a non-product MPO ($\chi_\text{mean} > 1$), we consider a reduced evolution time of $T=0.1$ with the step size fixed at $\Delta t=0.01$. In this setup, both objective functions completely disentangle the MPO, yielding a final average virtual bond dimension of $\chi_{\text{mean}}=1$ and thus share the same stopping criteria, thereby enabling a fair comparison of their performance. These convergence results for $\chi_\text{mean}$ are supported by the number of successful runs and average layer counts ($n_\text{layers}$), as shown in Fig.~\ref{fig:trotter_tfim_ts_10}. Regarding solver computation time, the distance-based objective function $\mathcal{\tilde{F}}(U_\text{ref}, W)$ is slower than the entropy-based objective function, $S_\text{ent}^{\alpha=1}$, for both solvers employed. This is expected, since $S_\text{ent}^{\alpha=1}$ relies on local entropy updates, whereas $\mathcal{\tilde{F}}(U_{\text{ref}}, W)$ requires computing a trace that involves contracting over the entire MPO. However, employing the distance-based objective function provides a means to terminate the computation once a desired fidelity or infidelity is achieved, a feature absent in the entropy-based formulation. In practical scenarios, this is advantageous, as the disentangled isometries can be used to load a target MPO onto a quantum device upto a specified accuracy. For the rest of the analysis that involves disentangling the MPO, we employ the distance-based objective function in conjunction with various Riemannian manifold solvers.

\subsubsection{Compressing Trotterized dynamics of different Hamiltonians\label{sec:mpo_ham_dyn}}

\begin{figure*}[t]
\includegraphics[width=\linewidth]{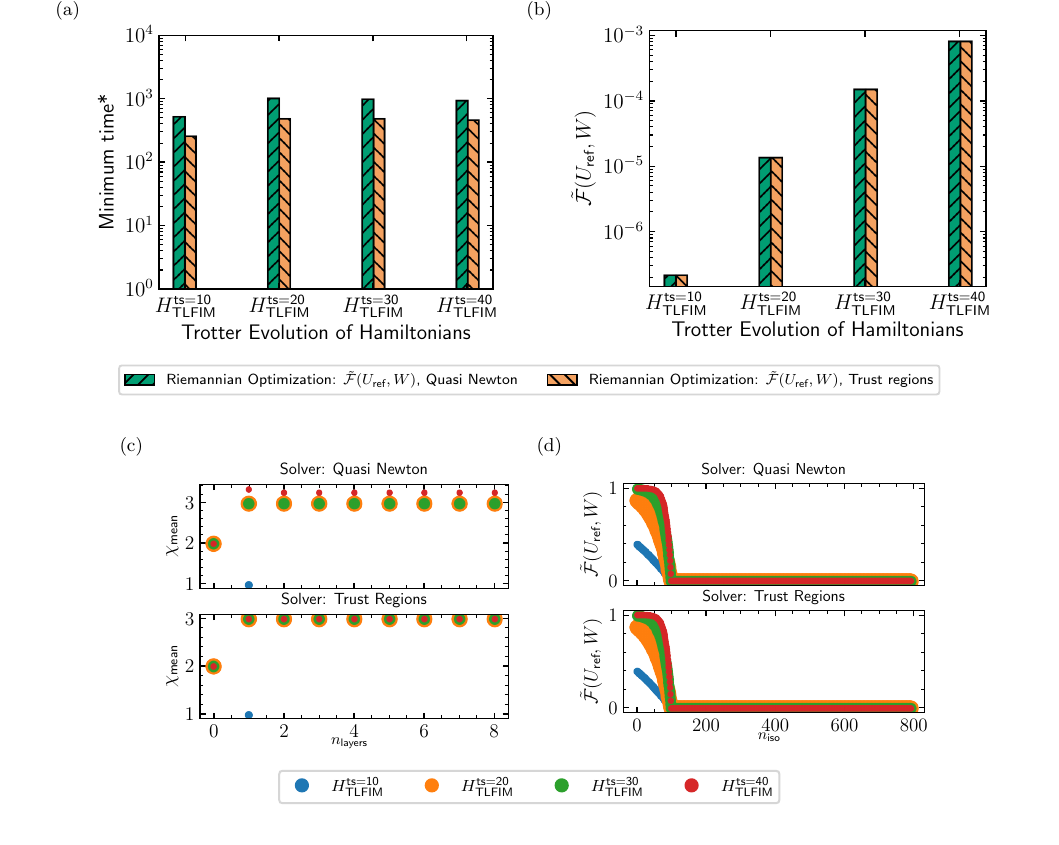}
\caption{Performance characteristics of the Riemannian disentanglers applied to MPOs encoding the second-order Trotter dynamics of the $N=100$-site TLFIM Hamiltonian for varying total evolution times $T \in \{0.1, 0.2, 0.3, 0.4\}$ at a fixed step size $\Delta t = 0.01$ (resulting in \{10, 20, 30, 40\} time steps, respectively). The objective function is fixed to the normalized Frobenius norm distance, $\tilde{\mathcal{F}}(U_\text{ref}, W)$, and data correspond to the initialization that yielded the shortest computation time among 100 independent runs. (a) Minimum computation time required to disentangle the MPO across varying final times (where $^{*}$ indicates the time required by the first layer; subsequent isometry layers do not change the objective function); (b) the final value of the objective function $\tilde{\mathcal{F}}(U_\text{ref}, W)$ after $n_\text{layers}=8$; (c) the average bond dimension of the MPO ($\chi_\text{mean}$) as a function of the number of disentangling layers ($n_\text{layers}$), where the \texttt{Trust Regions} solver achieves slightly better compression than the \texttt{Quasi Newton} solver; and (d) the distance measure $\tilde{\mathcal{F}}(U_\text{ref}, W)$ as a function of the number of applied isometries ($n_\text{iso}$).}
\label{fig:trotter_ham_diff_ts}
\end{figure*}

Returning to the MPO encoding the Trotterized dynamics of the TLFIM for a total time $T=0.2$ with time-step $\Delta t=0.01$ (as previously discussed in Sec.~\ref{sec:tfim_dyn_t_20}), we replace the entropy-based objective functions with the distance-based objective function, $\mathcal{\tilde{F}}(U_\text{ref}, W)$. In addition, we construct MPOs encoding the dynamics of the interacting SSH model, whose local Hamiltonian is given by 
\begin{equation*}
\begin{aligned}
h_{(i, i+1)} &= v(\sigma_{x}^{2i-1}\sigma_{x}^{2i} + \sigma_{y}^{2i-1}\sigma_{y}^{2i} + \delta\sigma_{z}^{2i-1}\sigma_{z}^{2i}) \\ & + w(\sigma_{x}^{2i}\sigma_{x}^{2i+1} + \sigma_{y}^{2i}\sigma_{y}^{2i+1} + \delta\sigma_{z}^{2i}\sigma_{z}^{2i+1}).
\end{aligned}
\end{equation*}
We consider two scenarios: (a) $\frac{v}{w}$ = 0.1 and $\frac{\delta}{w} = 0.1$ (governing the dynamics of the non-trivial SPT phase, $H_\text{ISSH}^\text{non-trivial}$), and (b) $\frac{w}{v}$ = 0.1 and $\frac{\delta}{v} = 0.1$ (governing the dynamics of the trivial SPT phase, $H_\text{ISSH}^\text{trivial}$). These parameters are used to generate the corresponding local unitaries $U_{(i, i+1)}$ and further construct the MPOs targeted for compression. The performance characteristics are summarized in Fig.~\ref{fig:trotter_ham_ts_20}. We notice that the objective function decreases and converges to a value between $10^{-6}$ and $10^{-4}$ using a single layer of unitaries (equivalent circuit depth being 2). This convergence incurs a cost in the representational space, signaled by an increase in the average bond dimension $\chi_\text{mean}$ of the final MPO from 2 initially to a final value of 6. In other words, the optimized isometries reconstruct the MPOs encoding the Trotterized dynamics of these Hamiltonians with an error of $\sim 10^{-5}$ at the expense of an expanded representation space. The time-to-convergence is comparable across the different Hamiltonians evolved, with the \texttt{Trust Regions} solver outperforming the \texttt{Quasi Newton} solver in speed while yielding identical convergence quality. Data correspond to the initialization requiring the minimum computation time among 100 independent runs. Computations are terminated either when the maximum number of layers ($n_\text{layers}^\text{max} = 8$) is reached or when the runtime exceeds a stipulated limit of 180 minutes.

\subsubsection*{Compressing Trotterized TLFIM dynamics for higher time steps}

We now investigate the performance of the solvers in compressing longer-time dynamics associated with the $H_\text{TLFIM}$ Hamiltonian. We construct MPOs that encode dynamics for a total evolution time of $T \in \{0.1, 0.2, 0.3, 0.4\}$ at a fixed time-step $\Delta t=0.01$, denoted by $U_\text{ref}^{T}$. We then apply the Riemannian solvers to find isometries $W$ that minimize the distance-based objective function, $\mathcal{\tilde{F}}(U_\text{ref}^{T}, W)$. As summarized in Fig.~\ref{fig:trotter_ham_diff_ts}, we observe similar performance trends as in the previous section~\ref{sec:mpo_ham_dyn}. The objective function decays upon the application of isometries, reaching values between $10^{-6}$ and $10^{-3}$, while demanding a higher representational cost as indicated by an increase in $\chi_\text{mean}$. Minor variations emerge between the solvers: for longer timescales, the \texttt{Trust Regions} solver achieves better representational efficiency, maintaining a lower saturation value $\chi_\text{mean}$ compared to the \texttt{Quasi Newton} solver. Across all scenarios, the objective function converges after a single layer of unitaries (circuit depth 2), irrespective of the solver. While the time-to-convergence is comparable across different final times, the convergence quality degrades with increasing final time. That is, finding isometries that compress MPOs at longer times demands a compromise in quality. One way to mitigate this loss is by decomposing longer times into repeated high-quality short-time compressions. For instance, rather than compressing an MPO for a final time of $T=0.4$, one can perform four successive compressions of $T=0.1$ steps. This approach reduces the accumulated error to $\sim 4 \times 10^{-6}$, compared to $10^{-3}$ for direct compression at $T=0.4$. Finally, among the solvers, the \texttt{Trust Regions} solver remains faster than the $\texttt{Quasi Newton}$ solver while resulting in identical solution quality.

\subsection{Optimizing the representation of LPDOs\label{sec:dlpdo}}

\begin{figure}[t]
\includegraphics[width=0.9\linewidth]{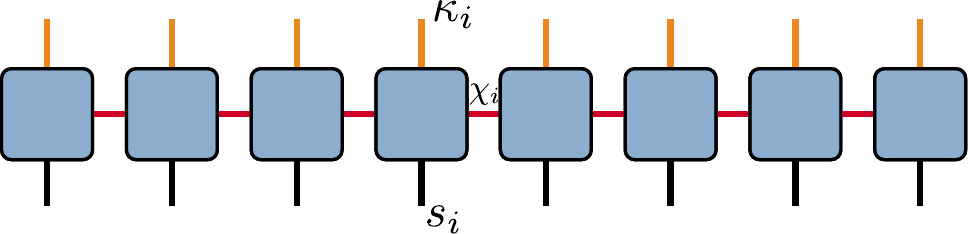}
\caption{Locally purified density operator (LPDO) representation of a mixed state. The physical indices at site $i$ are denoted by $s_{i}$ (black indices) with the coherent correlations encoded in $\chi_{i}$ (red virtual indices) and mixture correlations encoded in $\kappa_{i}$ (orange virtual indices).}
\label{fig:lpdo_rep}
\end{figure}

\begin{comment}
\begin{figure}[t!]
    \centering
    \includegraphics[width=0.4\linewidth]{isometry_action_vne.pdf}
    \caption{Second-renyi entropy is given by $-\log(\Tr(\rho^{2}))$, where $\Tr(\rho^{2})$ is computed using the non-trivial contraction.}
    \label{fig:sre}
\end{figure}
\end{comment}

\begin{figure*}[t]
\includegraphics[width=\linewidth]{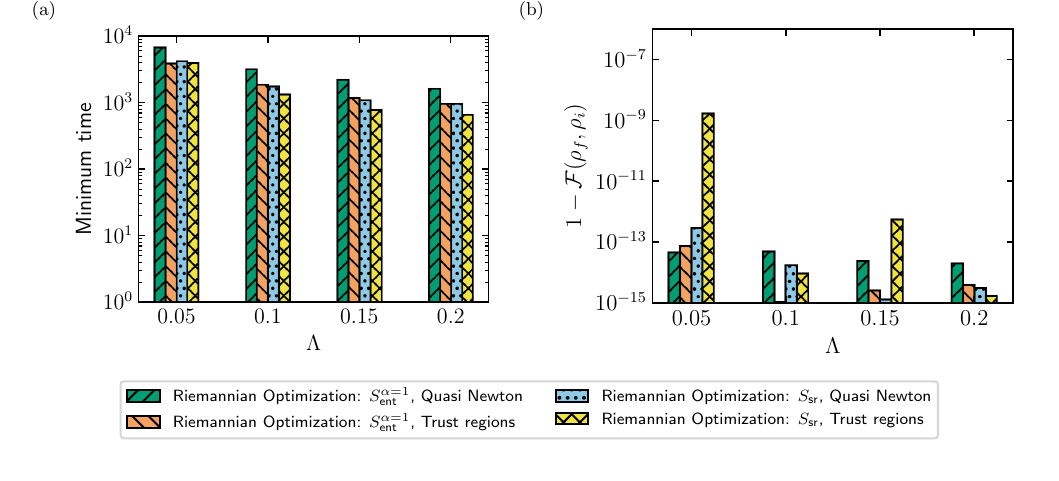}
\caption{Performance characteristics of the Riemannian disentanglers in optimizing a sub-optimally represented maximally mixed state ($\chi > 1$) and mapping it to its optimal counterpart ($\chi = 1$). The optimization protocol involves finding an isometry in the $\kappa$-subspace that prunes the $\chi$-correlations for a given cutoff, $\Lambda$. We profile disentangler performance using the entropy-based objective functions ($S_\text{ent}^{\alpha=1}$ and $S_\text{sr}$) with the \texttt{Quasi Newton} and \texttt{Trust Regions} solvers. Data correspond to the initialization requiring the minimum computation time among 100 independent runs. (a) Minimum time required to optimize the sub-optimal LPDO for varying cutoff, $\Lambda$; and (b) the infidelity of the optimized representation ($\rho_{f}$) relative to the initial sub-optimal representation ($\rho_{i}$), given by $1-\mathcal{F}(\rho_{f}, \rho_{i})$.}
\label{fig:lpdo_mms}
\end{figure*}

\begin{figure*}[t]
\includegraphics[width=0.9\linewidth]{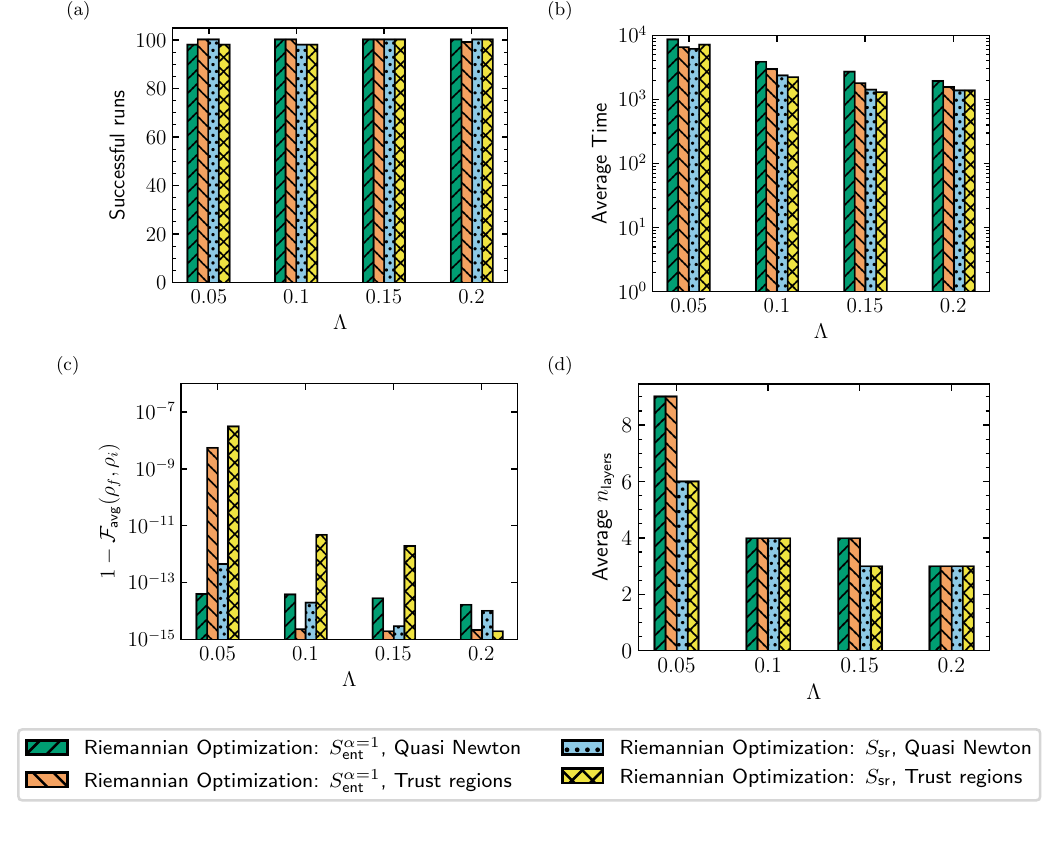}
\caption{Performance of the different solvers across 100 different initializations in optimizing the sub-optimal LPDO representation. (a) The number of successful initializations mapping the sub-optimal representation to its optimal counterpart for different cutoffs, $\Lambda$, demonstrating that all solvers largely remain robust to the initialization choice; (b) the average time required for optimization; (c) the average infidelity between the initial sub-optimal representation, $\rho_{i}$, and its optimized counterpart, $\rho_{f}$, given by $1-\mathcal{F}(\rho_{f}, \rho_{i})$; and (d) the average number of layers required to map $\rho_{i}$ to $\rho_{f}$. All metrics in (b)-(d) are averaged over the number of successful runs for each cutoffs $\Lambda$.}
\label{fig:lpdo_mms_avg}
\end{figure*}

LPDOs are one among many tensor network representations that efficiently represent mixed or noisy quantum states. In addition to encoding coherent correlations via virtual $\chi$-bonds (analogous to standard MPSs), LPDOs incorporate mixture correlations through an additional $\kappa$-index, as illustrated in Fig.~\ref{fig:lpdo_rep}. The corresponding density matrix $\rho$ is recovered by contracting the LPDO with its conjugate over the $\kappa$-indices. Furthermore, canonical constraints and, consequently, the notion of orthogonality center as in the MPS setting can be generalized to LPDOs, thus providing a systematic means to approximate the correlations and normalize the representation. Unlike MPOs, which do not inherently guarantee positivity, LPDOs satisfy positivity by construction. In addition to the gauge freedom in the $\chi$-space, LPDOs possess an additional gauge degree of freedom in the $\kappa$-space, as isometries acting within the mixture space leave the density matrix $\rho$ invariant.

In a recent work~\cite{Jamadagni_2026}, the authors exploit the gauge freedom in the $\kappa$-space to optimize LPDO representations. Specifically, they prune the rank of the virtual $\chi$-bonds — which encode coherent correlations — by finding suitable isometries in the $\kappa$-space. To demonstrate various optimization techniques, they consider a sub-optimal representation of the maximally mixed state ($\rho_{i}$ with $\chi > 1$) and compute isometries that map $\rho_{i}$ to an optimally represented mixed state ($\rho_{f}$ with $\chi = 1$). They observe that, during this pruning process, employing a large truncation cutoff $\Lambda$ does not diminish the fidelity between the final pruned state ($\rho_{f}$) and the initial state ($\rho_{i}$), defined as~\cite{Liang_2019}
\begin{equation}
\mathcal{F}(\rho_{f}, \rho_{i}) = \frac{\Tr[\rho_{f}\rho_{i}]}{\max(P(\rho_{f}), P(\rho_{i}))},
\end{equation}
with $P(\rho)$ denoting the purity of $\rho$, given by $\Tr[\rho^2]$. This result is counterintuitive: in the standard MPS simulations, choosing a high cutoff severely impacts the fidelity of the pruned state as significant singular values are discarded. However, for LPDOs representing maximally mixed states and states that are close to the maximally mixed limit, the truncation behaves differently, enabling high-fidelity retention despite aggressive pruning.

We now evaluate the performance of the solvers in mapping a sub-optimally represented maximally mixed state, $\rho_{i}$, to its optimal counterpart, $\rho_{f}$. That is, we apply the brick-wall-layered isometries in the $\kappa$-subspace untill $\chi=1$ and record key performance characteristics. Unlike the previous results — where the minimum layers to disentangle and the minimum computation time correspond to different optimizer initializations — in this scenario, all initializations disentangle in a fixed number of layers. As shown in Fig.~\ref{fig:lpdo_mms}, choosing a low cutoff requires a higher computation time across all solvers. This trend is expected, as aggressive pruning discards larger singular values, leading to a faster reduction in $\chi$. Across the various cutoff $\Lambda$, $\texttt{Trust Regions}$ solver with the $S_\text{sr}$ objective function yields the shortest computation time. However, this efficiency comes at the cost of fidelity, as the corresponding infidelity $\mathcal{\tilde{F}}(\rho_{f}, \rho_{i}) = 1 - \mathcal{F}(\rho_{f}, \rho_{i})$ remains high. As illustrated in Fig.~\ref{fig:lpdo_mms_avg}, solver performance remains largely insensitive to initialization. The average time-to-solution across different initializations largely follows the trends observed in the minimum time-to-solution. The average infidelity (infidelity averaged over all initializations) remains high at a low cutoff and decreases as the cutoff increases. Although this trend is consistently observed for a given solver, no universal trend distinguishes the performance among different solvers. Similarly, the average number of layers required to disentangle decreases with an increasing cutoff, with $S_\text{sr}$ as the objective function requiring the fewest layers for both solvers.

% In Fig.~\ref{fig:lpdo_mms}, we notice that the number of layers to disentangle the sub-optimal maximally mixed state decreases with increase in cutoff (across all the options set for the optimizer), which is expected as aggressive pruning discards even the heavy weight singular values leading to pruning in $\chi$. Among the different settings, the choice of $S_\text{tr}$ as the objective function along with $\texttt{Trust Regions}$ as the solver performs better in disentangling the sub-optimal representation, both in the minimum number of layers and also the compute time required. 

\section{Conclusion and Outlook~\label{sec:conclusion}}
To summarize, we have reviewed several disentangling algorithms designed to optimize tensor network representations by finding isometries or unitaries that minimize the entropy associated with a virtual index. To ensure reproducibility and facilitate broader application, we have packaged these methods in an open-source Julia package called \textsf{Disentanglers.jl}. The package supports Riemannian manifold-based disentanglers, incorporates tensor sketching techniques, and includes an implementation of the more popular Evenbly-Vidal environment-based disentangling algorithm. The construction of the Riemannian disentanglers leverages several packages from the Julia ecosystem: \textsf{Manifolds.jl} for manifold selection, \textsf{Manopt.jl} for choosing appropriate manifold based solvers, \textsf{DifferentiationInterface.jl/Zygote.jl} for computing numerical derivaties of the objective function, and \textsf{ITensors.jl} for underlying tensor manipulations. The workflow involves defining an objective function parameterized by an isometry on the chosen manifold, computing its numerical derivative, and applying a retraction function to map the gradient back onto the manifold, yielding an optimal isometry that minimizes the objective function. Within \textsf{Disentanglers.jl}, we implement multiple entropy-based objective functions and benchmark their performance in disentangling random normalized tensors, evaluating both computation time and the reduction in von Neumann entropy across the virtual index, signifying the quality of disentanglement. Furthermore, we benchmark tensor-sketch and Evenbly-Vidal disentangling algorithms against the Riemannian approach. Our findings demonstrate that Riemannian disentanglers—particularly when paired with \texttt{Trust Regions} and \texttt{Quasi Newton} solvers—are generally more performant than alternative methods, albeit accompanied by higher computational costs.

To demonstrate the utility of the disentangling algorithms, we present strategies and profile their capability to disentangle/optimize tensor network representations such as the MPSs, MPOs and LPDOs. From a practical viewpoint, disentangling MPSs yields unitaries that facilitate quantum circuit compilation — specifically, their conjugate transposes can be used to prepare target states on a quantum device. Similarly, disentangling the MPOs results in obtaining unitaries that further compress the dynamics encoded by the MPO. From a representational perspective, these algorithms can be employed to compress LPDO representations, that are efficient at encoding noisy quantum states. We report the performance characteristics of Riemannian disentanglers - combined with various solvers from \textsf{Manopt.jl} and different objective functions - for their capability to disentangle/optimize these different representations. In addition to analyzing the performance of entropy-based objective functions, we introduce and profile the Frobenius-norm distance-based objective function for compressing MPO representations. This demonstrates the flexibility and extensibility of the \textsf{Disentanglers.jl} package in seamlessly integrating new objective functions.

We now elucidate several avenues for future work. While we have employed disentanglers to optimize 1D tensor network representations, it would be interesting to explore their applicability and performance in optimizing higher dimensional representations, for instance: MERA~\cite{Evenbly_2009}, isoTNS~\cite{Kadow_2023, Sappler_2026} among others~\cite{Tomasz_2026b}. From a package development perspective, it would be beneficial to make the sequential disentangling algorithms (as in disentangling MPS/MPO and optimizing the LPDO representation) MPI-compatible~\cite{Sun_2024, Mansuroglu_2026} and further GPU-compatible~\cite{Ringoot_2025}~\bibnote{In the documentation, the "GPU integration" section describes the source-code modifications required to enable GPU computing.} (using packages like \textsf{KernelAbstractions.jl}, \textsf{JACC.jl}, \textsf{NextLA.jl}), allowing for exploitation of compute on high-performing computing clusters. Furthermore, it remains straightforward to integrate new objective functions into the Riemannian disentangling framework and thereby interesting to investigate the performance of the solvers when coupled with new objective functions~\cite{hasselgren_2026, green_2026, yang_2026}. In addition, it remains to be explored on how several other tensor network-based workflows~\cite{Styliaris_2025, Tomasz_2026a, Wei_2026, Gibbs_2025, Le_2025, Zhou_2021, Oskari_2026} especially adaptive truncation and symmetry constraints can possibly benefit from the disentangling algorithms implemented in \textsf{Disentanglers.jl}.

\section*{Code Availability}
The code for \textsf{Disentanglers.jl}~\cite{disentanglers_doe}, including the profiling code, is available on GitHub at \href{https://github.com/amitjamadagni/Disentanglers.jl}{https://github.com/amitjamadagni/Disentanglers.jl}; the documentation is hosted on GitHub Pages at \href{https://amitjamadagni.github.io/Disentanglers.jl/}{https://amitjamadagni.github.io/Disentanglers.jl/}.

\section*{Acknowledgments}
A.J. and E.D. are supported by the U.S. Department of Energy, Office of Science, Advanced Scientific Research Program, Early Career Award under contract number ERKJ420. This research used resources of the Compute and Data Environment for Science (CADES) and Experimental Computing Laboratory (ExCL) both at the Oak Ridge National Laboratory, which is supported by the Office of Science of the U.S. Department of Energy under Contract No. DE-AC05-00OR22725. We thank Bo Xiao, Nathan Johnson, George Arapantonis, Varadharajan Muruganandam for insightful discussions.

% The package is hosted at

\bibliography{refs}

\end{document}